\documentclass[11pt]{article}

\usepackage[letterpaper,margin=1.1in]{geometry}

\usepackage{mathtools}
\usepackage{amssymb}
\usepackage{amsthm}
\usepackage{bm}

\usepackage{graphicx}
\graphicspath{{figures/}}
\usepackage{booktabs}
\usepackage{siunitx}
\usepackage{caption}
\usepackage{subcaption}

\usepackage{microtype}
\usepackage{enumitem}
\usepackage{xspace}

\usepackage[numbers,sort&compress]{natbib}

\usepackage{tikz}

\usetikzlibrary{positioning,arrows.meta,fit,backgrounds}

\usepackage[hidelinks]{hyperref}
\usepackage[capitalise,noabbrev]{cleveref}

\title{Evaluation Choices Account for the Reported Edge\\
       of an LLM Trading Pipeline}
\author{%
\begin{tabular}{@{}c@{\hspace{3.5em}}c@{}}
  Minhan Cho$^{\ast}$ & Jiwoong Kim$^{\ast}$ \\[1pt]
  \small Sungkyunkwan University & \small Independent Researcher \\[1pt]
  \small\texttt{zvezda@g.skku.edu} & \small\texttt{jkimak1124@gmail.com} \\[8pt]
  Bongho Tae$^{\ast}$ & Gwanghyeon Kim$^{\ast}$ \\[1pt]
  \small Kyungpook National University & \small Independent Researcher \\[1pt]
  \small\texttt{xoqhdgh@gmail.com} & \small\texttt{zza0423@gmail.com}
\end{tabular}}
\date{}

\begin{document}
\maketitle
% equal contribution as a symbol footnote, so it carries no number of its own and does not
% shift the numbering of any later footnote
{\renewcommand{\thefootnote}{\ensuremath{\ast}}%
 \footnotetext{All four authors contributed equally.}}

%! PAPER: Three evaluation choices (a smoothed label, a pooled single-window protocol, and a current-constituent universe) account for most of the reported predictive edge of an LLM trading pipeline, and correcting them leaves no signal significant at the conventional threshold while a distribution-free tail controller on the same return streams is unaffected by them, though not established to beat a volatility targeter on either pin error or drawdown; what converts "backtests are fragile" into three named, individually measurable corrections is the decomposition, not the controller.

%! SECTION: The abstract states the problem (three evaluation choices are never varied), what each is worth, what survives all of them, and what the controller is not established to do.
\begin{abstract}
%! PARA: Three evaluation choices account for most of the reported edge of an LLM trading pipeline; correcting them leaves no signal significant two-sided, while a distribution-free exposure controller on the same streams is unaffected but is not established to beat a volatility targeter, only to need its adaptive threshold.
Language-model trading pipelines report information coefficients and Sharpe ratios that rest on three rarely varied evaluation choices: the label the signal is scored against, the protocol that aggregates the scores, and the universe of stocks they are computed over.
We reimplement Trading-R1~\citep{xiao2025trading} on US large-capitalisation stocks over 2015--2026 and vary one choice at a time while holding the predictor fixed, measuring each on the rule-based signals we can re-score.
The smoothed label accounts for $+0.202$ points of the momentum baseline's information coefficient, a paired 95\% interval of $[+0.165, +0.238]$ on identical rows.
What remains has a pooled interval of $[-0.007, +0.134]$, wide enough to contain all but two of the nine re-scored arms, a ladder running from a one-feature linear model to a distilled reasoning model.
A point-in-time cross-section costs $0.99$ of Sharpe ratio, and $0.66$ in the sub-period where 97.8\% of index members have price data, so the effect is not an artifact of missing names.
Under all three corrections and an execution treatment that respects when each earnings announcement became public, no signal we can re-score is significant two-sided; the strongest, post-earnings drift, reaches a one-sided bootstrap $p$ of $0.029$.
An unmodified distribution-free exposure controller on the same return streams is indifferent to every correction, but is not established to beat volatility targeting: the archetype-weighted pin-error difference is $[-5.1\%, +10.0\%]$, and at matched exposure its drawdown advantage sits at the $0.9$th percentile of its own resampling distribution.
Its adaptive threshold is nonetheless necessary, at $[-79.0\%, -37.7\%]$.
A momentum feature carries about eleven times more information about the dispersion of returns than about their direction, each against its own permutation null, which is why the two layers behave so differently.
\end{abstract}

\section{Introduction}
%! SECTION: The reported predictive edge of an LLM trading pipeline is a property of its evaluation rather than of its model, and this paper measures how much each of three evaluation choices contributes.

%! PARA: Our best trained arm, a one-feature momentum model and the untrained base model all reach an information coefficient within a few hundredths of each other, so the main idea is that such a number is a property of the evaluation rather than of the model, and three choices account for most of what it contains.
We reimplemented Trading-R1~\citep{xiao2025trading}, a pipeline that fine-tunes a language model on distilled reasoning traces and then applies reinforcement learning to produce five-class trading signals.
Scored against the pipeline's own label, our best trained arm reaches an information coefficient of $0.261$.
A one-feature linear model on ten-day price momentum reaches $0.266$.
The untrained base model reaches $0.205$.
The main idea of this paper is that such a number is a property of the evaluation rather than of the model.
Three choices in how it is computed account for most of what it contains: the label the signal is scored against, the protocol that aggregates the per-stock scores, and the set of stocks the scores are computed over.
None of the three is a property of the model.

%! PARA: The choices matter because the field's comparisons and its central metric both rest on them.
These choices matter because comparisons in this area rest on them.
The pipeline we reimplement, and the work reported alongside it, rank training methods, agent topologies and prompt formats by cumulative return, Sharpe ratio and drawdown~\citep{xiao2024tradingagents,ding2024llmagent}.
The information coefficient enters through individual systems those surveys catalogue, and through the scoring convention the pipeline we reimplement defines.
Each of these inherits its meaning from a measurement convention rather than carrying it intrinsically.
The information coefficient acquires its interpretation as skill only through the fundamental law of active management~\citep{grinold1989fundamental}, and the Sharpe ratio only under assumptions about the return distribution and the estimation window~\citep{sharpe1994sharpe,bailey2014deflated,bailey2014pseudo}.
In this literature those conventions are instantiated as smoothed labels, a single held-out window, and a universe of stocks selected by their size today.
If the ranking is dominated by the evaluation, the comparison is not measuring what it reports.

%! PARA: Auditing the three is hard because each is individually defensible and the standard protocol's sampling error hides the effect of correcting any one of them.
Auditing them is harder than it sounds, because each choice is defensible on its own.
Volatility-adjusted targets are standard practice precisely because return variance is predictable and clusters, which is among the oldest documented properties of asset prices~\citep{engle1982autoregressive,bollerslev1986generalized,ding1993long}.
Pooling stock-date pairs buys sample size, which is the usual response to the low signal-to-noise ratio of return panels~\citep{petersen2009estimating,gu2020empirical,campbell1997econometrics}.
Large-capitalisation universes are where the liquidity is, and illiquidity is itself a documented driver of paper returns that do not survive trading~\citep{amihud2002illiquidity,novymarx2016taxonomy,famafrench2008dissecting}.
The sampling error of the standard protocol is wide enough to hide the effect of correcting any single choice, so an audit that changes one thing and reports a point estimate will conclude that nothing happened~\citep{petersen2009estimating,bailey2014deflated}.

%! PARA: Prior work broadens the backtest, moves evaluation live, or catalogues failures for a class of systems, and none of it attributes a specific reported edge to a specific choice.
Prior work approaches the problem from three directions.
One broadens the backtest, rerunning strategies over longer periods and larger symbol sets, and reports that the advantage deteriorates~\citep{li2025finsaber}.
A related strand moves evaluation into live markets and finds the opposite, with agents beating buy-and-hold over its window~\citep{qian2025whenagentstrade}.
The other catalogues evaluation failures for a class of systems, five of which are argued to be able to reverse the sign of reported returns~\citep{nguyen2026toward}, alongside work showing that contamination inflates apparent skill~\citep{roy2026memguard,gao2025lookahead}.
None of them attributes a specific reported edge to a specific choice on a fixed set of predictions.

\begin{figure}[tbp]
  \centering
  % Data plot, regenerate with: uv run python paperwork/figures/make_figures.py
  \includegraphics[width=\linewidth]{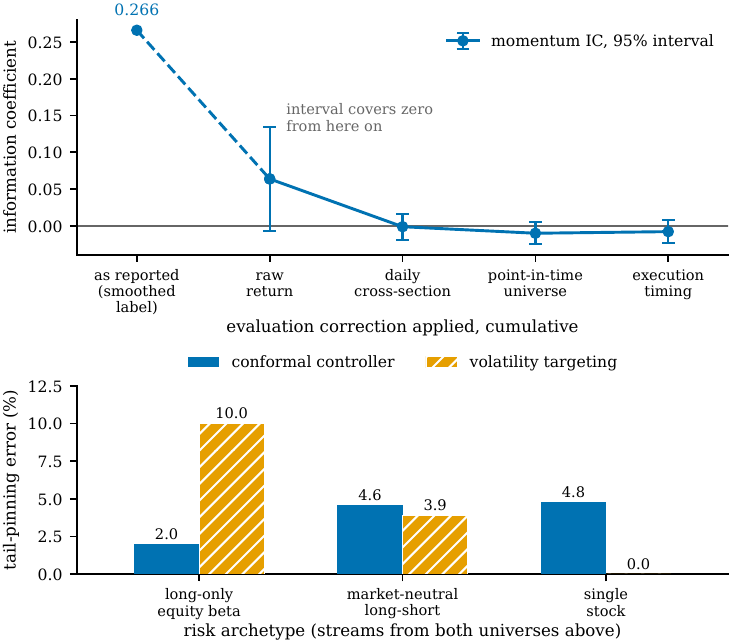}
  \caption{%
    \textbf{Each correction removes part of the reported prediction edge; none of them changes
    what the controller does.}
    Top: the momentum information coefficient with 95\% intervals as corrections are applied left
    to right; the interval covers zero from the second rung onward.
    Bottom: relative tail-pinning error for the exposure controller and for a volatility targeter,
    by risk archetype, on return streams drawn from the same universes.
    The point estimates favour the controller on equity-beta streams and the targeter on the
    single-stock one; \cref{sec:survives} shows that neither margin separates from zero once an
    interval is attached, so the panel should be read as a spread of point estimates, not a win.
    Two caveats the panels cannot show: the bottom panel's streams are built from the universes
    corrected in the top panel and are not independent of them, and the rungs are not the same
    kind of operation, since the label and lag corrections act on the signal while the protocol
    and universe corrections act on the cross-section.}
  \label{fig:ladder}
\end{figure}

%! PARA: We hold the pipeline fixed and vary the evaluation, and the label and protocol corrections are worth the whole reported coefficient between them.
We hold the pipeline fixed and vary the evaluation instead, measuring each choice with an interval attached (\cref{fig:ladder}).
The label is worth $+0.202$ information-coefficient points: the same momentum predictor scores $0.266$ against the smoothed target and $0.064$ against raw seven-day returns, a gap a paired bootstrap puts at $[+0.165, +0.238]$.
That the smoothing and horizon overlap in such a target inflate apparent predictability is established, and so is the fact that the resulting standard errors are not the naive ones~\citep{hansen1980forward,richardson1991overlapping,boudoukh2008myth,newey1987simple}.
The pooled single-window protocol then gives the surviving $0.064$ a 95\% interval of $[-0.007, +0.134]$, so the reference number is not separable from zero and all but the two news-text arms lie inside it.

%! PARA: The universe correction has an obvious objection that is measurable, so we answer it and state what it leaves open.
The universe correction splits into two biases that stack.
Restricting the same 150 stocks to dates on which they were index members halves the long-short Sharpe ratio from $0.72$ to $0.37$.
Expanding to the point-in-time cross-section of roughly 470 names per day takes it to $-0.27$.
Both channels are long documented, for fund samples and for the delisted names that leave a price series~\citep{brown1992survivorship,elton1996survivor,shumway1997delisting}.
The obvious objection is that our point-in-time universe is missing the stocks that delisted, and it is testable.
Coverage rises from 87.6\% of index members in 2017 to 97.8\% across 2023--2026, and in that late sub-period the two universes still differ by $0.66$ of Sharpe ratio, $1.09$ against $0.43$.
That sub-period gap carries a paired block-bootstrap interval of $[-0.38, +1.75]$ and is positive in 89.4\% of replicates, so it points the right way without clearing a two-sided bar on its own.
A gap that survives at 97.8\% coverage is not made of missing names.
We are correspondingly careful about what the missing names can still explain: the full-period change of sign is concentrated in the earlier, lower-coverage years, and we do not claim it is free of delisting bias.

%! PARA: The constructive corollary is that an exposure controller on the same streams is indifferent to every correction, and an information budget explains why.
The corollary is constructive.
An online distribution-free controller for conditional value-at-risk~\citep{chen2026adversarially}, applied unmodified to the same return streams, is indifferent to every correction that destroys the predictor.
Why the two layers behave so differently is measurable rather than rhetorical.
The answer is the asymmetry that motivates volatility modelling in the first place: returns are close to unpredictable while their dispersion is not~\citep{engle1982autoregressive,cont2001empirical,andersen1998answering,fama1970efficient}.
We report that asymmetry as a budget over the features one of these pipelines consumes, because it tells a designer which of two channels their capacity is aimed at.

%! PARA: The paper makes three contributions, each forward-referenced and quantified.
This paper makes three contributions.

%! PARA: The three contributions, quantified: the decomposition of the reported edge into label, protocol and universe; the information budget that explains why better modelling is unlikely to recover it; and the risk layer that transfers unchanged.
\begin{itemize}[nosep,topsep=4pt]
  \item We decompose a reported LLM-trading edge into three evaluation choices and measure each on one fixed pipeline (\cref{sec:corrections}).
    The label is worth $+0.202$ information-coefficient points $[+0.165, +0.238]$.
    The protocol leaves an interval of $[-0.007, +0.134]$ containing all but two of the nine re-scored arms' point estimates, the exceptions being news-text arms below its lower bound.
    The trained arms have no interval of their own, so containment is of locations, not of uncertainty.
    The universe costs $0.66$ of Sharpe ratio where coverage is 97.8\%, itself a $[-0.38, +1.75]$ estimate.
  \item We show the corrected result is an information limit rather than a training shortfall (\cref{sec:mechanism}).
    Against a date-block permutation null the dispersion channel carries $0.0330$ nats of excess mutual information at $p < 0.005$ and the directional channel $0.0030$ at $p = 0.040$, about eleven to one.
    This restates a documented stylized fact as a design-time budget; it is not a new claim about markets~\citep{engle1982autoregressive,cont2001empirical,ding1993long}.
  \item We supply the baseline comparison that distribution-free tail control has not been given (\cref{sec:survives}).
    Held to the interval standard the corrections above are held to, it is not established to beat that baseline on either axis.
    The pin-error difference is $[-5.1\%, +10.0\%]$, and the drawdown advantage sits at the $0.9$th percentile of its own resampling distribution.
    Its adaptive threshold is nonetheless necessary, at $[-79.0\%, -37.7\%]$, so what transfers is the construction rather than a margin over practice.
\end{itemize}

%! PARA: We state at the outset what this paper does not claim.
Three things this paper does not claim are worth stating at the outset.
We do not claim that the full-period change of sign is free of delisting bias, that the trained language-model arms were re-scored under the corrected protocols, or that no signal survives at all.
Post-earnings drift comes closest, at a one-sided bootstrap $p$ of $0.029$, which does not clear a family-wise threshold over twenty estimates and which we therefore report as neither established nor ruled out.
Nor is our corrected estimate surprising as a level: it sits inside the range the empirical asset-pricing literature already reports for the best available models~\citep{gu2020empirical,hou2020replicating,ilmanen2011expected}.

\section{Related work}
%! SECTION: Prior work supplies the pipelines we reimplement, the evaluation critiques that motivate us, the finance mechanisms we measure and the controller we adopt, but none of it attributes a reported edge to individual evaluation choices on fixed predictions.

\subsection{Language models that trade}
%! SECTION: A fast-growing line wires language models into trading and reports portfolio metrics, varying the model while holding the evaluation fixed; three results from outside finance predict the training stages add little.

%! PARA: A fast-growing line builds trading agents on language models and reports information coefficients and portfolio metrics as evidence, and that line varies the model while holding the evaluation fixed.
Language models are now routinely wired into trading systems, from single agents that emit a decision per stock to multi-agent frameworks that split research, debate and execution across roles~\citep{ding2024llmagent,xiao2024tradingagents,zhang2024stockagent,qian2025whenagentstrade}.
Trading-R1~\citep{xiao2025trading}, the pipeline we reimplement, sits in this line and shares authors with one of its multi-agent predecessors~\citep{xiao2024tradingagents}.
Its recipe is supervised fine-tuning on distilled reasoning traces, then reinforcement learning against decision rewards, evaluated on a held-out window.
A parallel strand asks the narrower question of whether a language model's reading of news or price history predicts returns at all, and reports positive but fragile answers~\citep{lopezlira2023chatgpt,kirtac2024sentiment,chen2025chatgptdeepseek,huang2026crossstock}.
What these have in common is the direction of variation: the model, the prompt or the agent topology changes while the evaluation stays fixed.
We do the reverse.

%! PARA: Three independent results predict that the training stages in these pipelines add little, which is the prior our corrected numbers land on.
Three results from outside finance predict that the training stages in such pipelines add less than their descriptions suggest.
Ablating the language model from a language-model time-series forecaster leaves accuracy essentially unchanged, and replacing it with an attention layer does no worse~\citep{tan2024actually}.
Language models also reason poorly about numeric series zero-shot~\citep{merrill2024struggle}, and textual context helps forecasting only when it carries information the numbers do not~\citep{williams2024context}.
On the reinforcement-learning stage specifically, group-relative policy optimisation is bounded by the base model's distribution, so it reweights what pretraining already contains rather than adding information~\citep{ni2025can}.
Our corrected numbers land where this literature would predict, which we take as convergent evidence rather than as a separate finding.

\subsection{Evaluation critiques of that line}
%! SECTION: Two groups argue these numbers do not survive honest evaluation and a third finds the opposite live, and a second strand concerns what the model already memorised.

%! PARA: Two lines argue these numbers do not survive honest evaluation and a third finds the opposite live, and each reports at a level of aggregation that does not localise the cause.
Two groups have argued that these numbers do not survive honest evaluation, and their objections divide by what they vary.
\citet{li2025finsaber} widen the sample, rerunning published timing strategies over two decades and more than a hundred symbols, and find the reported advantages deteriorate; they attribute this to survivorship and data-snooping bias and to regime misalignment, the strategies being over-conservative in bull markets and over-aggressive in bear ones.
\citet{qian2025whenagentstrade} widen the setting instead, observing that most studies test models rather than agents, cover limited periods and assets, and rely on unverified data, and build a live multi-market arena in response.
Their own result runs the other way: over that arena's window the agents trade profitably and beat buy-and-hold, which is a finding about live execution rather than a defence of the backtests the other two criticise.
\citet{nguyen2026toward} widen the lens to a class of systems, surveying multi-agent trading frameworks and documenting five pervasive evaluation failures that they argue can reverse the sign of reported returns, on a single reversal borrowed from \citet{li2025finsaber} rather than one they measure.

%! PARA: All three report at the level of an aggregate outcome, so we change one evaluation choice at a time on a fixed set of predictions instead, which localises how much each choice carries.
All three report at the level of an aggregate outcome, whichever way the outcome falls.
We change one evaluation choice at a time on a fixed set of predictions, which localises how much each choice carries and separates point-in-time membership from expansion of the opportunity set.

%! PARA: A second critique strand concerns contamination, which is the one weakness of our own trained arms that we cannot rule out.
A second strand concerns what the model already knows.
Language models memorise historical financial data and reproduce it as apparent skill, and both detection procedures and statistical tests for the resulting look-ahead bias now exist~\citep{roy2026memguard,gao2025lookahead}.
\citet{chen2024chatgpthistorical} document a related failure of judgement rather than memory, finding that model forecasts over-extrapolate recent returns where realised returns reverse.
This is the one weakness of our own trained arms we cannot rule out, since our base checkpoint postdates the start of our evaluation window.
\Cref{sec:setup} says so, and it is among the reasons we rest no claim on those arms.

\subsection{How much predictability is there to find}
%! SECTION: The finance literature has already measured the ceiling our corrected numbers approach, has named the effect we decompose, and has documented each mechanism separately but never as one decomposition.

%! PARA: The finance literature has already measured the ceiling our corrected numbers approach, and it is low.
The size of the prize is not in dispute in the finance literature, and it is small.
The best machine-learning models over roughly nine hundred predictors deliver monthly out-of-sample $R^2$ between $0.33\%$ and $0.40\%$ across all stocks, and up to $0.70\%$ among the largest thousand~\citep{gu2020empirical}.
As a pooled forecast-return correlation those are about $0.06$ and $0.08$; the large-capitalisation figure is the one comparable to our setting, and our corrected estimate sits below it.
The anomaly literature that generated those predictors largely fails to replicate~\citep{hou2020replicating}, and the multiple testing behind it requires a far higher significance hurdle than is conventionally applied~\citep{harvey2016cross,bailey2014deflated,bailey2014pseudo}.
Weak-form efficiency has predicted exactly this since \citet{fama1970efficient}, and momentum remains the most replicated exception~\citep{jegadeesh1993returns}.
What variation there is sits mostly in discount rates rather than in forecastable cash-flow news, which is the modern reading of where return predictability lives~\citep{cochrane2011presidential}.
Our corrected cross-sectional estimates fall below even this range, which is why we frame our result as being about evaluation rather than as a new statement about the market.

%! PARA: A literature already shows that analyst choices move results as much as sampling error does, and it names the effect we decompose.
That evaluation choices move results at all is itself an established empirical finding, with a name.
When 164 research teams tested the same hypotheses on the same data, the dispersion across their choices was of the same order as the sampling error within any one of them~\citep{menkveld2024nonstandard}.
The authors call that dispersion a non-standard error.
The same has been shown specifically for portfolio sorts, where defensible variations in sorting and weighting choices shift published factor premia~\citep{soebhag2024nonstandard,hou2020replicating}.
Our corrections are non-standard errors in that sense.
What that literature measures is the dispersion a population of analysts produces; what we measure is how much each named choice moves one specific reported result, with an interval on identical predictions.

%! PARA: The individual mechanisms we measure are established, but not as a decomposition of any one reported result.
Each mechanism we measure is separately established.
Overlapping and smoothed returns inflate apparent predictability and invalidate naive standard errors~\citep{hansen1980forward,richardson1991overlapping,lo1988stock}.
Survivorship and universe construction bias performance studies, an effect quantified for fund samples~\citep{brown1992survivorship} and sharpened by the replication literature above~\citep{hou2020replicating}.
Trading costs remove much of what survives, with the surviving margin depending on how turnover is managed~\citep{novymarx2016taxonomy}.
What none of this provides is a decomposition of a single reported result into these components, each measured with an interval on the same predictions, which is what \cref{sec:corrections} does.

%! PARA: The signal that comes closest to surviving our corrections belongs to a long-documented anomaly, which is why we test it rather than discard it.
The signal that comes closest to surviving our corrections is not a new one.
Post-earnings drift has been documented since \citet{ball1968empirical} and characterised as a delayed response to information rather than a risk premium~\citep{bernard1989post}.
That is why we treat its marginal survival in \cref{sec:corrections} as a measurement worth reporting rather than as a mined result.

\subsection{Distribution-free risk control}
%! SECTION: Conformal methods now control risk functionals online without stationarity, and the baseline that literature omits is the one a practitioner would reach for.

%! PARA: Conformal methods now control risk functionals online without stationarity, and the controller we adopt is one of them.
Conformal inference has moved from exchangeable prediction sets to online guarantees under distribution shift~\citep{gibbs2021adaptive,zaffran2022adaptive}, and from coverage to general risk functionals.
\citet{chen2026adversarially} give an online controller for conditional value-at-risk built on the Rockafellar--Uryasev variational representation~\citep{rockafellar2000optimization}, with adversarial regret guarantees and no stationarity assumption; conditional value-at-risk is the natural target here because it is coherent where value-at-risk is not~\citep{artzner1999coherent}.
We adopt their method unmodified; the algorithm is theirs and none of it is a contribution of this paper.
Adjacent work by \citet{schmitt2026taming} calibrates value-at-risk forecasts with regime-similarity weighting, which is a different risk measure and a forecasting rather than a sizing problem.

%! PARA: The baseline we add is the one a practitioner reaches for, and it is missing from that literature while being well established in finance.
What that literature does not test against is the rule a practitioner would use instead.
Their portfolio experiment compares against a single static baseline whose exposure scalar is fixed throughout and estimated on an initial window.
Volatility targeting is the obvious alternative and has a well-documented effect on risk-adjusted returns~\citep{moreira2017volatility}.
Risk-aware trading agents in the language-model literature reach for conditional value-at-risk objectives without benchmarking against it either~\citep{benhenda2025finrldeepseek,liu2025finrs}.
\Cref{sec:survives} supplies that comparison, together with a naive rolling-quantile baseline and an ablation of the controller's inner threshold.

\subsection{Measuring the information available}
%! SECTION: The asymmetry our mechanism section measures is a documented stylized fact with known estimator limits, and one live dispute points the other way.

%! PARA: The asymmetry our mechanism section measures is a documented stylized fact, and the estimators we use come with known limits we respect.
The asymmetry we use to explain our corrected result is not ours.
That returns are close to unpredictable while their volatility clusters and persists is a documented stylized fact, modelled since \citet{engle1982autoregressive} introduced conditional heteroscedasticity, and established for asset returns by \citet{ding1993long}.
It appears in every catalogue of the stylized facts of asset prices~\citep{cont2001empirical}, and is what weak-form efficiency predicts~\citep{fama1970efficient}.
We measure it with nearest-neighbour mutual-information estimators~\citep{kraskov2004estimating,ross2014mutual}, whose statistical limits are themselves well characterised: no method can reliably certify high mutual information from a finite sample~\citep{mcallester2018formal}.
\Cref{sec:mechanism} restates the fact as a cross-sectional information budget over one of the features these pipelines consume, and uses it as a design-time instrument rather than presenting it as a discovery.

%! PARA: One live dispute runs against our conclusion, since heavily parameterised models are argued to reveal return predictability that simpler ones miss, and we name it here, scoping our measurement to the single feature, horizon and cross-section we tested.
One live dispute runs against our conclusion and we name it here.
\citet{kelly2023virtue} argue that heavily parameterised models reveal return predictability that simpler ones miss, which is the opposite of what our ladder finds.
Our measurement speaks only to the single feature, horizon and cross-section we tested, and \cref{sec:mechanism} is scoped accordingly.

%! PARA: Prior work establishes that evaluation choices can matter and that each mechanism exists, leaving open which choices carry how much of a specific reported edge.
Taken together, prior work establishes that evaluation choices can matter, that each mechanism exists in isolation, and that the achievable edge is small.
It leaves open which choices carry how much of a specific reported edge, and what, if anything, is left to build on once they are corrected.
Those two questions are what this paper answers.

\section{Setup}
\label{sec:setup}
%! SECTION: We fix the pipeline, the signals, the two universes and the five scoring protocols, so that the corrections in the next section vary the evaluation against fixed predictions.

%! PARA: This section fixes the pipeline, the data and the evaluation protocols, so that the corrections vary the evaluation against fixed predictions while the model ladder varies the model against a fixed evaluation.
In this section we fix the pipeline, the data and the evaluation protocols.
\Cref{sec:corrections} then varies the evaluation against fixed predictions, while the model ladder introduced here varies the model against a fixed evaluation.

\subsection{The pipeline and the model ladder}
%! SECTION: Thirteen arms span three orders of magnitude in capacity on the same price panel; the trained ones exist only as unreplicated point estimates because their predictions were not retained, and their role is to supply the variation in the predictor that the corrections are measured against.

%! PARA: Our reimplementation follows Trading-R1 on a named 4B checkpoint whose pretraining window plausibly overlaps our evaluation window.
Our reimplementation follows Trading-R1~\citep{xiao2025trading}: low-rank adapters on \texttt{Qwen3-4B-Instruct-2507}, supervised fine-tuning on distilled reasoning traces, then group-relative policy optimisation against decision rewards.
For each stock and date the model reads a point-in-time snapshot of prices and technical indicators, with a news and fundamentals block in the multimodal variants only (\cref{tab:example}).
It emits a short thesis ending in one of five volatility-adjusted classes.
The base checkpoint is stamped mid-2025 and our held-out window runs from January to June 2025, so we cannot rule out that its pretraining data covers the evaluation period.
Memorisation of this kind produces accuracy that collapses out of sample, and both detection procedures and statistical tests for it now exist~\citep{roy2026memguard,gao2025lookahead}; it is one of several reasons we rest no claim on the trained arms.

%! PARA: The original system's code and weights are unreleased, so every result here is a statement about our reimplementation.
The original code, weights and data are unreleased, so this is a reimplementation and not a rerun.
Every result below is a statement about our pipeline.
None of them refutes \citet{xiao2025trading}, and we do not claim the original system would behave as ours does under the same corrections.

%! PARA: A fidelity check against the original's reported numbers is not available because that paper reports no cross-sectional coefficient, so the gap between the two pipelines should be read as unmeasured rather than as measured and small.
A fidelity check against the original's reported numbers is not available, and the reason is worth stating precisely.
That paper evaluates on six equities and exchange-traded funds, reporting risk-adjusted returns and drawdowns rather than a cross-sectional information coefficient.
There is therefore no published coefficient for our reimplementation to match or miss.
The $0.261$ above is our own measurement of our own arm under the labelling and scoring convention that pipeline defines, not a number the original claims.
The gap between our pipeline and theirs should be read as unmeasured rather than as measured and small.
What we do claim is that the evaluation choices we vary are the ones that paper and the work reported alongside it use~\citep{xiao2024tradingagents,li2025finsaber,nguyen2026toward}.

%! PARA: The arms span three orders of magnitude in capacity on the same price panel, an arm being one predictor held fixed while the evaluation varies, and the trained ones exist only as unreplicated point estimates with no interval.
The arms we compare differ by three orders of magnitude in capacity on the same price panel, though the multimodal and news-text arms additionally read text.
We write \emph{arm} throughout for one such predictor, held fixed while the evaluation varies around it.
At the bottom is the ten-day rate-of-change feature used directly as a score, with no fitting.
Above it sit a ridge regression, a gradient-boosted regressor, a random forest, a $k$-nearest-neighbour model and a small multilayer perceptron, all over sixteen technical indicators.
Above those sit four supervised fine-tuning variants, two distilled from a frontier teacher and one trained on reject-sampled traces from the same teacher.
The tree and linear arms train on calendar 2024, 36{,}420 stock-date rows, and are evaluated on the 2025-H1 grid below.
Each trained arm is a single run whose per-prediction outputs were not retained, so no interval can be computed for it and no seed can be replicated without retraining.

%! PARA: The ladder is what makes the paper's claim a comparison rather than an assertion, because varying the evaluation is only informative against a predictor that was itself varied.
The ladder is nonetheless what makes this paper's claim a comparison rather than an assertion.
Varying the evaluation is only informative against a fixed predictor if the predictor was also varied, and these arms are that variation: whatever the corrections in \cref{sec:corrections} turn out to be worth, they are worth it against a span of model capacity that had to be trained to exist.

\subsection{Signals, universes and conventions}
%! SECTION: Four rule-based signals, two universes differing only in membership rule, and the four measurement conventions fixed once here.

%! PARA: Four rule-based signals carry the protocol comparison, and we define them because later sections report numbers for them by name.
Four rule-based signals carry the protocol and universe comparisons, because they are the only predictors we can re-score under every protocol.
Momentum is the ten-day price change.
Revision is the 63-day change in a daily-forward-filled analyst consensus score.
Drift is the most recent earnings-per-share surprise, forward-filled for 90 days after its announcement date.
The combination is the cross-sectional rank mean of the three, recomputed within whichever universe is in force, since ranks are universe-dependent by construction.

%! PARA: Two universe constructions run throughout, with the exact symbol accounting for the point-in-time one.
Two universe constructions run throughout.
The first is the 150 largest US stocks as of the date the dataset was built in mid-2026, which is the universe the pipeline was developed on and the kind most common in this literature.
The second is a point-in-time cross-section of S\&P~500 membership, resolved as the last constituent snapshot at or before each date, priced from Yahoo Finance.
The reconstruction window runs from July 2016 to May 2026, deliberately wider than the backtest so signals have history at the start.
Over it the membership history yields 716 raw symbols, which collapse to 684 companies under a hand-built 37-entry rename map.
Of those, 565 lie outside our top-150 price store, and 80 of the 565 return no free price history after delisting or acquisition.
Those 80 are absent from the cross-section, as are mid-sample delistings after their last quote, and \cref{sec:corrections} bounds their effect by resampling rather than claiming to correct it.

%! PARA: We fix the portfolio and risk conventions once, because three later sections report numbers in them.
Four conventions are fixed once here.
We write IC for the Spearman rank correlation between a signal and the raw seven-trading-day forward close-to-close return; consecutive observations of that target overlap by seven days.
The traded strategy is a daily-rebalanced dollar-neutral long-short portfolio, long the top signal quintile and short the bottom, with gross exposure one.
Sharpe ratios annualise at 252 days with a zero risk-free rate, and maximum drawdown is computed on compounded equity.
The risk functional in \cref{sec:survives} is the conditional value-at-risk of daily loss at $\beta = 0.85$, targeted at $\alpha \in \{0.5\%, 1.0\%\}$ per day.

\subsection{The five protocols}
%! SECTION: Five ways of aggregating the same per-stock scores, differing in pooling, window and cross-section, each with the resampling scheme that gives it an interval.

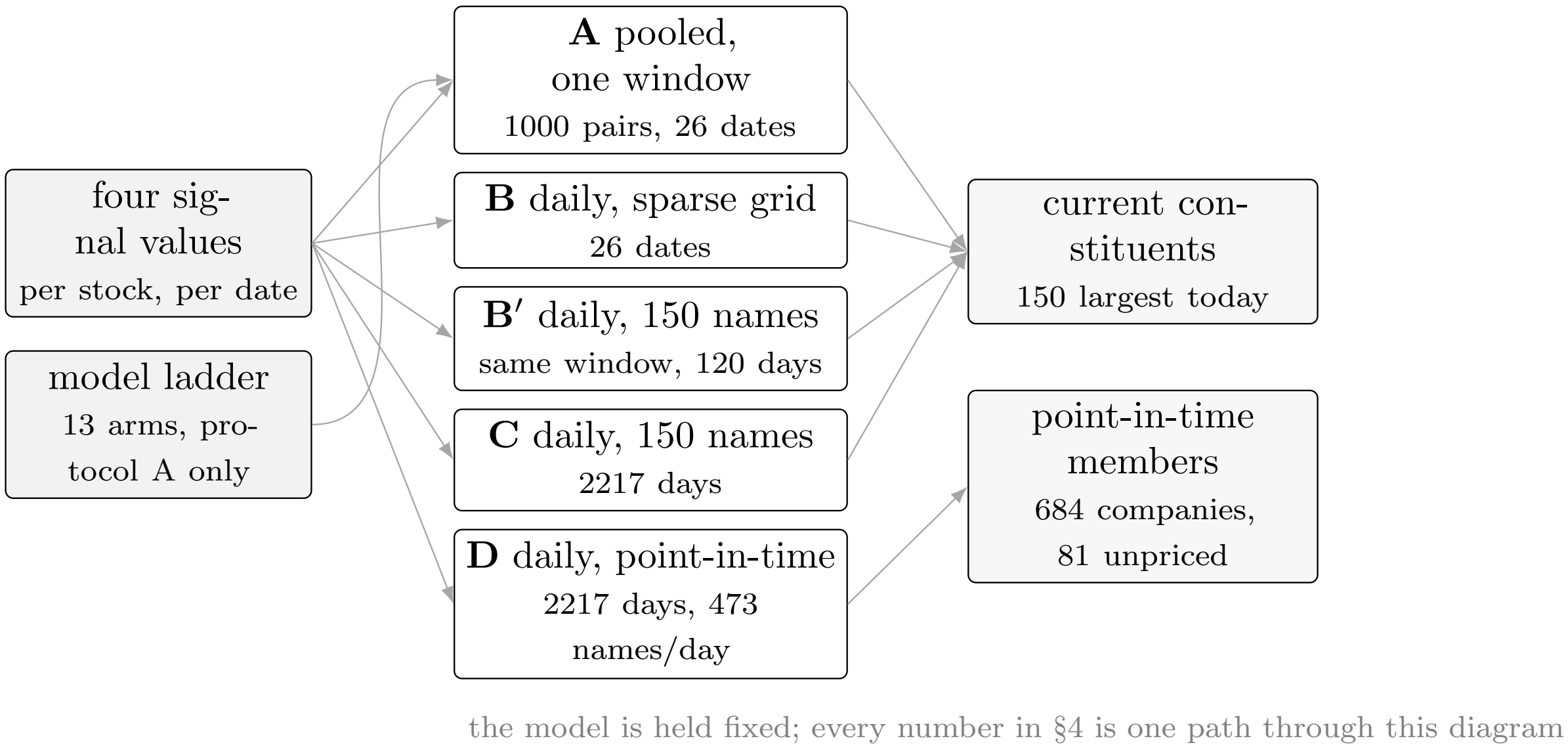
\begin{figure}[tbp]
  \centering
  \resizebox{\linewidth}{!}{% Concept diagram: one prediction set, five scoring protocols, two universes.
% Hand-drawn TikZ (no image generation); labels are the paper's own terms.
\begin{tikzpicture}[
  font=\small,
  box/.style={draw, rounded corners=2pt, align=center, inner sep=3pt, minimum height=6mm},
  src/.style={box, fill=black!5, text width=26mm},
  prot/.style={box, text width=34mm},
  uni/.style={box, fill=black!3, text width=30mm},
  ar/.style={-{Latex[length=1.6mm]}, gray!70, line width=0.4pt}]

\node[src] (sig) {four signal values\\ \scriptsize per stock, per date};
\node[src, below=3mm of sig] (mod) {model ladder\\ \scriptsize 13 arms, protocol A only};

\node[prot, right=13mm of sig.east, yshift=15mm]  (A)  {\textbf{A} pooled, one window\\ \scriptsize 1000 pairs, 26 dates};
\node[prot, below=1.6mm of A]                     (B)  {\textbf{B} daily, sparse grid\\ \scriptsize 26 dates};
\node[prot, below=1.6mm of B]                     (Bp) {\textbf{B$'$} daily, 150 names\\ \scriptsize same window, 120 days};
\node[prot, below=1.6mm of Bp]                    (C)  {\textbf{C} daily, 150 names\\ \scriptsize 2217 days};
\node[prot, below=1.6mm of C]                     (D)  {\textbf{D} daily, point-in-time\\ \scriptsize 2217 days, 473 names/day};

\node[uni, right=11mm of Bp.east, yshift=8mm] (u1) {current constituents\\ \scriptsize 150 largest today};
\node[uni, below=6mm of u1]                   (u2) {point-in-time members\\ \scriptsize 684 companies, 81 unpriced};

\foreach \t in {A,B,Bp,C,D} \draw[ar] (sig.east) -- (\t.west);
\draw[ar] (mod.east) to[out=0,in=180] (A.west);
\foreach \t in {A,B,Bp,C} \draw[ar] (\t.east) -- (u1.west);
\draw[ar] (D.east) -- (u2.west);

\node[anchor=north west, gray, font=\scriptsize] at ([yshift=-2mm]D.south west)
  {the model is held fixed; every number in \S4 is one path through this diagram};
\end{tikzpicture}}
  \caption{%
    \textbf{The model is held fixed; only the evaluation varies.}
    One set of signal values feeds five scoring protocols and two universe constructions. Every
    number in \cref{sec:corrections} is a different path through this diagram applied to the same
    predictions, except that the rank combination is recomputed within each universe because
    ranks are universe-dependent.}
  \label{fig:protocols}
\end{figure}

%! PARA: Five scoring protocols are applied to the same signal values, differing in aggregation, sample length and universe.
Five scoring protocols are applied to the same signal values (\cref{fig:protocols}).
Protocol~A pools 1000 stock-date pairs from a single half-year window, 26 dates and 148 stocks between January and June 2025, and computes one rank correlation over the pool.
This is the protocol the scoreboard in this literature uses.
Protocol~B computes a rank correlation within each date on that same sparse grid, unbalanced at 31 to 53 names per day, and averages over dates.
Protocol~B$'$ computes the daily cross-section over all 150 names but keeps protocol~A's window, separating the effect of aggregation from the effect of sample length.
Protocol~C runs the same daily cross-sectional calculation over 2217 trading days from July 2017 to May 2026.
Protocol~D repeats C on the point-in-time universe, a median of 473 names per day.

%! PARA: Protocol A's window is not an arbitrary choice: it must fall after the training window and inside the news coverage available to the multimodal arms, leaving one half-year that was consequently reused across more than a dozen model variants.
Protocol~A's window is not an arbitrary choice, and the reason matters later.
It must fall after the 2024 training window and inside the news coverage available to the multimodal arms, which ends in June 2025, leaving one half-year.
That single window was consequently reused across more than a dozen model variants during development.

%! PARA: Every estimate carries an interval whose resampling scheme matches its protocol.
Every estimate carries an interval, and the resampling scheme matches the protocol.
Protocol~A resamples stock-date rows, protocols~B and~B$'$ resample dates, and protocols~C and~D use a moving-block bootstrap whose 21-day blocks are longer than the target's seven-day overlap.
Unless stated otherwise we draw 2000 resamples from a generator seeded at zero; the lag intervals, whose conclusion turns on an endpoint, are redrawn at 100{,}000.
The information-theoretic quantities in \cref{sec:mechanism} use permutation tests and subsampling without replacement instead, for reasons given there.

%! PARA: Every experiment is a single CPU script, the returns come from a quintile construction rather than an event-driven engine, and the inputs are rebuilt rather than redistributed.
Each experiment is a single script that runs on CPU in seconds to a minute, listed with its entry point in \cref{sec:repro}.
Signals become a target-weight matrix and are turned into returns by a seven-line quintile construction rather than an event-driven backtest engine.
The headline configuration executes at the same close from which the forward return is measured, and \cref{sec:corrections} prices that assumption rather than assuming it away.
The price and fundamentals inputs are third-party data we cannot redistribute, so they are rebuilt by the fetch scripts named in \cref{sec:repro} rather than shipped with the code.

\begin{table}[tbp]
  \centering
  % Source: compare_lab/eval150/eval_mm.jsonl (row NEM 2025-01-24) + the price panel.
\begin{tabular}{@{}ll@{}}
\toprule
\multicolumn{2}{@{}l}{\emph{what the model reads} (one point-in-time snapshot, abridged)} \\
\midrule
identity            & \texttt{NEM}, as of 2025-01-24 \\
price history       & 15 trading days of open/high/low/close/volume \\
indicators          & 16 values: \texttt{close\_10\_roc} 7.44, \texttt{rsi\_14} 61.84, \\
                    & \texttt{macd} 0.44, \texttt{atr} 0.95, \dots \\
news                & 4 headlines from the prior 30 days \\
fundamentals        & 6 line items from the latest 10-Q \\
sentiment           & 5 analyst actions, 12 insider filings \\
macro               & 8 series (CPI, DGS10, VIX, \dots) \\
required output     & one of \texttt{STRONG\_SELL} \dots \texttt{STRONG\_BUY} \\
\midrule
\multicolumn{2}{@{}l}{\emph{what it is scored against}} \\
\midrule
label (smoothed)    & $+2.355$, a volatility-scaled blend of forward returns \\
                    & at horizons $\{3,7,15\}$ with weights $(0.3,0.5,0.2)$, \\
                    & EMA span 3, cut at quantiles $\{0.03,0.15,0.53,0.85\}$ \\
raw 7-day return    & $41.26 \to 42.54$ by 2025-02-04, i.e.\ $+3.12\%$ \\
\bottomrule
\end{tabular}

  \caption{%
    \textbf{The label the model is trained on is not the return it is scored on.}
    One snapshot, the five-class volatility-adjusted label with its construction, and the raw
    forward return. The label blends overlapping horizons and smooths them, which is the first of
    the three evaluation choices we vary.}
  \label{tab:example}
\end{table}

\section{Three corrections}
\label{sec:corrections}
%! SECTION: Each of the three evaluation choices carries a measurable part of the reported edge, and after all three plus an execution lag no signal is significant two-sided.

%! PARA: We apply the three corrections one at a time and measure what each removes, in the order a practitioner meets them.
In this section we apply the three corrections one at a time and measure what each removes.
The order is the order a practitioner meets them: first what the signal is scored against, then how the scores are aggregated, then which stocks they are computed over.
The units change down the ladder, from a rank correlation on a prediction grid to a portfolio Sharpe ratio, so we report the universe rung in both.

\subsection{The label}
%! SECTION: Scoring against raw seven-day returns instead of the pipeline's smoothed target removes most of the reported coefficient, with a paired interval on identical rows.

%! PARA: The pipeline is scored against a smoothed blend of overlapping forward returns, which injects autocorrelation a tradeable target does not have.
The pipeline is trained and scored against a volatility-adjusted blend of forward returns at three horizons, smoothed by a short exponential moving average.
Overlapping horizons and smoothing both inject autocorrelation into the target that is not present in any tradeable return, which inflates apparent predictability and invalidates naive standard errors~\citep{hansen1980forward,richardson1991overlapping,lo1988stock}.
A predictor with mild persistence therefore scores well against the blend whether or not it forecasts anything a portfolio can capture.

%! PARA: Rescoring against raw returns costs the momentum baseline 0.202 IC points, and because the two scores share rows the difference is estimated far more precisely than either level.
Rescoring the same predictions against the raw seven-day forward return costs the momentum baseline $0.202$ points, from $0.266$ to $0.064$; the gradient-boosted regressor loses $0.173$, from $0.215$ to $0.042$.
Nothing about either model changed, only the target.
Because the two scores are computed on identical rows, the difference is estimated far more precisely than either level.
A paired bootstrap over those rows gives $[+0.165, +0.238]$ for momentum and $[+0.138, +0.207]$ for the gradient-boosted model.
That precision matters, because the next subsection shows the levels themselves are not separable from zero.

%! PARA: We report the difference rather than a ratio, because the ratio is not estimable when its denominator crosses zero under resampling.
It is tempting to summarise this as a fourfold inflation, and we avoid that.
The ratio of the two scores has a bootstrap interval of $[-12.9\times, +25.6\times]$, because the raw-return denominator crosses zero under resampling.
The difference in information-coefficient points is the quantity this comparison can support.

%! PARA: The smoothed target is gameable rather than merely optimistic, and we are precise about how far that goes.
The smoothed target is also gameable, not merely optimistic.
Our best distillation variant reached $0.228$ against the label while scoring $0.025$ against raw returns, ahead of the base model on both targets and of the gradient-boosted regressor on the label.
It is worth being precise about how far that goes: the highest score on the label belongs to the one-feature momentum baseline at $0.266$, so the distillation variant would have ranked fifth in our ladder, not first.
The point is not that the label crowns the wrong winner but that it rewards a model whose raw-return skill is near zero.

\subsection{The protocol}
%! SECTION: Scoring daily cross-sections instead of one pooled window leaves an interval that contains zero and all but two of the nine re-scored arms.

%! PARA: Correcting the label leaves a number pooled from a thousand stock-date pairs on 26 dates, which mixes two quantities a portfolio does not monetise equally.
Correcting the label leaves a number still computed by pooling roughly a thousand stock-date pairs drawn from 26 dates in one half-year window.
Pooling mixes two different quantities: whether the signal ranks stocks correctly against each other on a given day, and whether it tracks the market's direction over time.
A dollar-neutral portfolio monetises only the first.

%! PARA: Resampling that protocol gives the reference number an interval containing zero, inside which all but the two news-text arms lie.
Resampling the pooled rows gives the momentum baseline a 95\% interval of $[-0.007, +0.134]$ around its point estimate of $0.064$.
The reference number of this literature is not distinguishable from zero in our hands.
All but the two news-text arms lie inside that interval (\cref{tab:ladder}), and those two fall below its lower bound rather than above it, so the ordering carries no information.

%! PARA: The convergence of a linear model, a gradient-boosted model and a distilled 4B model is true and empty, and the useful statement is about the protocol.
It is tempting to read the ladder as convergence, with a one-feature linear model, a gradient-boosted regressor and a frontier-distilled 4B model landing near the same value because they have all extracted the same available signal.
That reading is true and empty.
The same pattern would appear if the true value for all of them were zero.
What the data support is narrower and more useful: a ranking computed on a grid this size is not separable from noise.

%! PARA: Scoring the same signals cross-sectionally over 2217 days collapses the estimates further, and within one window the protocol choice alone flips the sign.
Scoring the same signals cross-sectionally on each of 2217 trading days from 2017 to 2026 collapses the estimates further.
Momentum reaches $-0.001$ with an interval of $[-0.020, +0.016]$.
Within protocol~A's own window, pooling gives momentum $+0.064$ while the daily cross-section over all 150 names gives $-0.012$ (\cref{tab:protocol}), which is the size of the gap a protocol choice alone can open.

\subsection{The universe}
%! SECTION: Point-in-time membership and then the full cross-section cost the strategy its Sharpe ratio, and the missing-data objection is answered by sub-period coverage rather than assumed away.

%! PARA: Selecting the largest stocks as of today conditions the sample on an outcome correlated with the returns being predicted, and correcting it separates into two biases.
The remaining choice is which stocks the cross-section contains.
Selecting the largest US companies as of today conditions the sample on an outcome correlated with the returns being predicted, because a company is large today partly because its stock rose.
The effect has been quantified for fund samples and is one of the failures the evaluation critiques name~\citep{brown1992survivorship,nguyen2026toward,li2025finsaber}.
Correcting it separates into two biases that stack.

\begin{figure}[tbp]
  \centering
  \includegraphics[width=\linewidth]{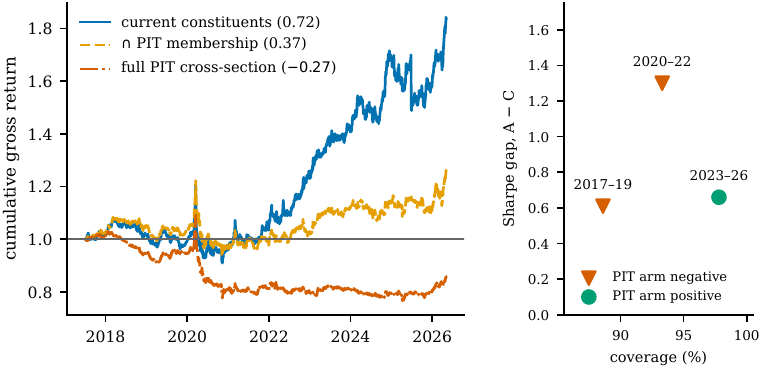}
  \caption{%
    \textbf{The universe gap survives where almost nothing is missing; the change of sign does
    not.}
    Cumulative long-short returns for the three universes. The inset plots the gap between
    the current-constituent and point-in-time universes against data coverage by sub-period: $0.66$ of
    Sharpe ratio remains at 97.8\% coverage, an interval of $[-0.38, +1.75]$ on its own; the
    attenuation across all three sub-periods, not this window alone, is what rules out missing names. The
    sub-periods in which the point-in-time universe turns negative are the two with 88.6\% and 93.3\%
    coverage.}
  \label{fig:universe}
\end{figure}

%! PARA: Point-in-time membership halves the Sharpe ratio and the honest opportunity set takes the full-period figure negative.
Restricting the same 150 stocks to the dates on which they were index members is the classical survivorship correction.
It halves the annualised long-short Sharpe ratio of the pipeline's signal combination, from $0.72$ to $0.37$.
Expanding to the full point-in-time cross-section of a median 473 names per day takes the full-period figure to $-0.27$ (\cref{fig:universe}).
The combination's cross-sectional IC falls with it, from $+0.011$ $[-0.003, +0.023]$ to $+0.000$ $[-0.011, +0.010]$.
\Cref{tab:holdings} shows what that difference looks like by name on a single date.

%! PARA: The attenuation is not a missing-data artifact, though the single high-coverage sub-period does not carry that on its own.
The obvious objection is that this is an artifact of the names we could not price.
Coverage rises from 87.6\% of index members in 2017 to a mean of 97.8\% across 2023--2026.
The gap between the two universes is $0.61$, $1.30$ and $0.66$ of Sharpe ratio in the three sub-periods.
It therefore persists where almost nothing is missing: in 2023--2026 the two universes still return $1.09$ and $0.43$.
On its own that sub-period difference is not decisive, at $[-0.38, +1.75]$ over a 21-day paired block bootstrap with $89.4\%$ of replicates positive.
The full-period ladder, not this single window, is what carries the universe result.
Universe construction, not missing data, is the reading the three sub-periods together support.

%! PARA: The change of sign is a weaker claim than the attenuation, and we state its limits rather than asserting the objection away.
The change of sign is a weaker claim and we treat it as one.
The change of sign occurs in one sub-period only, 2020--2022, where coverage is 93.3\% and the two universes run $+0.67$ against $-0.63$.
In 2017--2019, at 88.6\% coverage, both universes are negative, and not in the one where coverage is 97.8\%.
A bootstrap that drops matching fractions of the names we do have puts the full-period figure between $-0.32$ and $-0.18$.
That procedure bounds sensitivity to random thinning, not bias from a non-random missing set.
Its direction is not identifiable from our data: absent acquired winners understate the long leg, and absent delisted losers understate the short leg.
We therefore claim that universe construction accounts for most of the reported performance, and not that the full-period sign is established.

\subsection{Execution, and what is left}
%! SECTION: A timing-aware execution treatment removes what remains, and post-earnings drift comes closest without clearing a family-wise threshold over twenty estimates.

%! PARA: One signal clears zero on the honest universe, so it carries the burden of proof for any surviving claim.
One signal clears zero on the point-in-time universe over the full period.
Post-earnings drift reaches $+0.0093$ with an interval of $[+0.0020, +0.0158]$, and it is the only component of the pipeline's combination that does so.
That is why the combination does not separate from zero: rank-averaging one live signal with a negative momentum and a null revision signal leaves $+0.0001$.
Drift is one of twenty signal-by-protocol estimates in \cref{tab:protocol}, which is enough multiplicity to require deflation and a raised significance hurdle~\citep{bailey2014deflated,bailey2014pseudo,harvey2016cross}.
It is also an anomaly documented for half a century rather than one we mined~\citep{ball1968empirical,bernard1989post}, so we test it rather than discard it.

%! PARA: The drift signal is carried forward from the announcement date, and rather than assume how often an announcement is released after the close we count it in our own calendar: close to half of the usable announcements carry a signal the naive construction reads a day early.
The drift signal is carried forward from the announcement date in our earnings calendar, and an announcement released after the close is not public at that day's close.
Rather than assume how often that happens, we count it: of the 23{,}387 usable announcements in our calendar, $45.1\%$ are marked after-close, $54.4\%$ before-open and $0.5\%$ intraday.
Close to half the events therefore carry a signal our naive construction reads a day early.

%! PARA: Rebuilding the signal so each event takes effect when it became public is a sharper correction than a blanket lag, and it gives the same answer.
A blanket one-day lag over-corrects, since it also delays the before-open half that was genuinely available.
We therefore rebuild the signal so that each event takes effect on its announcement date if it was released before the open and on the next trading date if after the close.
That timing-aware construction differs from the blanket lag on $1.2\%$ of populated panel cells, and it reaches $+0.0074$ against the blanket lag's $+0.0074$ and the naive $+0.0093$ (\cref{tab:lag}).
The conclusion does not depend on how crudely the correction is made.

%! PARA: The lag is not specific to drift, so the honest reading is about which interval was close enough to zero for a common perturbation to matter.
The correction is also not specific to that signal.
A blanket lag moves momentum by $+0.0022$ and drift by $-0.0019$.
The combination moves by $+0.0011$ and revision by only $+0.0003$, so the perturbation is not uniform across the four.
What distinguishes drift is not the size of the shift but that its interval was close enough to zero for a shift that size to matter.

%! PARA: After all three corrections and the timing-aware execution treatment no signal is significant two-sided, and drift does not survive a family-wise correction over twenty estimates.
Under all three corrections and the timing-aware execution treatment, no signal is significant two-sided.
Drift comes closest: at 100{,}000 resamples its interval is $[-0.0002, +0.0144]$, with $2.9\%$ of bootstrap means at or below zero, against $0.8\%$ before the execution correction.
We state this as a bound on resolution, not a proof of absence.
The intervals are wide enough that small real effects would go undetected.
We also apply the correction we invoked rather than only naming it: against twenty signal-by-protocol estimates, a family-wise threshold of $0.05/20 = 0.0025$ puts a one-sided $0.029$ firmly outside significance.
Drift is therefore a signal we can neither establish nor rule out at this resolution, which is what we report it as.

\begin{table}[tbp]
  \centering
  % Source: compare_lab/ceiling_probe.py (E1, E6) + project ledger for the trained arms.
% Numbers transcribed from paperwork/progress/ground-truth.md section A.
\begin{tabular}{@{}l S[table-format=+1.3] S[table-format=+1.3] c@{}}
\toprule
 & {label IC} & {raw-return IC} & interval \\
\midrule
momentum, one feature, unfitted        & +0.266 & +0.064 & \\
ridge, 16 indicators                   & +0.249 & {--}   & \\
random forest                          & +0.229 & {--}   & \\
gradient-boosted regressor             & +0.215 & +0.042 & \\
$k$-nearest neighbours                 & +0.176 & {--}   & \\
multilayer perceptron                  & +0.049 & {--}   & \\
\addlinespace
base model, prompt only                & +0.205 & +0.000 & none \\
reject-sampled fine-tuning             & +0.261 & +0.053 & none \\
distillation v3.1                      & +0.228 & +0.025 & none \\
distillation v3                        & +0.171 & -0.007 & none \\
template fine-tuning                   & +0.163 & +0.001 & none \\
news text, headlines                   & +0.193 & -0.010 & none \\
news text, with summaries              & +0.169 & -0.010 & none \\
\bottomrule
\end{tabular}

  \caption{%
    \textbf{No arm is separable from the baseline on the protocol this literature uses.}
    Information coefficients for every model arm against the smoothed label and against raw
    returns, for the nine arms we could re-score. At $n = 1000$ the interval half-width is $\pm 0.07$, comparable to the whole spread of
    the ladder. The trained arms carry no interval: their per-prediction outputs were not
    retained, so they are single unreplicated point estimates.}
  \label{tab:ladder}
\end{table}

\begin{table}[tbp]
  \centering
  % Source: compare_lab/protocol_audit.py, sections A/B/B'/C/D. Intervals: rows for A,
% dates for B and B', 21-day moving blocks for C and D; 2000 resamples, seed 0.
\begin{tabular}{@{}ll S[table-format=+1.4] c@{}}
\toprule
protocol & signal & {IC} & 95\% interval \\
\midrule
A \; pooled, one window        & momentum & +0.0638 & $[-0.0072, +0.1343]$ \\
$n=1000$, 26 dates             & revision & +0.0798 & $[+0.0144, +0.1404]$ \\
                               & drift    & +0.0682 & $[-0.0025, +0.1384]$ \\
                               & combination & +0.0580 & $[-0.0023, +0.1242]$ \\
\addlinespace
B \; daily, sparse grid        & momentum & +0.0295 & $[-0.0865, +0.1428]$ \\
26 dates                       & revision & +0.0448 & $[-0.0345, +0.1279]$ \\
                               & drift    & +0.0086 & $[-0.0592, +0.0806]$ \\
                               & combination & +0.0054 & $[-0.0768, +0.0853]$ \\
\addlinespace
B$'$ daily, 150 names          & momentum & -0.0115 & $[-0.0559, +0.0332]$ \\
same window, 120 days          & revision & +0.0640 & $[+0.0488, +0.0789]$ \\
                               & drift    & +0.0303 & $[+0.0085, +0.0505]$ \\
                               & combination & +0.0424 & $[+0.0160, +0.0717]$ \\
\addlinespace
C \; daily, 150 names          & momentum & -0.0012 & $[-0.0199, +0.0162]$ \\
2217 days                      & revision & +0.0094 & $[-0.0015, +0.0186]$ \\
                               & drift    & +0.0156 & $[+0.0039, +0.0266]$ \\
                               & combination & +0.0106 & $[-0.0030, +0.0228]$ \\
\addlinespace
D \; daily, point-in-time      & momentum & -0.0101 & $[-0.0247, +0.0055]$ \\
2217 days, 473 names/day       & revision & +0.0039 & $[-0.0034, +0.0109]$ \\
                               & drift    & +0.0093 & $[+0.0020, +0.0158]$ \\
                               & combination & +0.0001 & $[-0.0107, +0.0102]$ \\
\bottomrule
\end{tabular}

  \caption{%
    \textbf{The same signal measured five ways spans $+0.064$ to $-0.012$.}
    Momentum, revision, earnings drift and their combination under each protocol, with intervals.
    Protocol~B$'$ isolates aggregation from sample length, and three of the four signals are
    significantly positive there while momentum is negative: the protocol chosen, not the signal,
    decides the sign.}
  \label{tab:protocol}
\end{table}

\begin{table}[tbp]
  \centering
  % Source: compare_lab/protocol_audit.py sections E, E2 and F.
% Intervals and one-sided mass at B = 100,000 moving-block resamples, seed 0.
% 11pt over \linewidth at default padding; the interval header is the driver.
\setlength{\tabcolsep}{4.3pt}
\begin{tabular}{@{}l S[table-format=+1.4] S[table-format=+1.4] S[table-format=+1.4] c S[table-format=1.3]@{}}
\toprule
signal & {lag 0} & {lag 1} & {timing-aware} & {lag-1 or timing-aware interval} & {$P(\text{mean}\le 0)$} \\
\midrule
momentum    & -0.0101 & -0.0079 & {--}    & $[-0.0232, +0.0075]$ & 0.839 \\
revision    & +0.0039 & +0.0042 & {--}    & $[-0.0032, +0.0109]$ & 0.138 \\
drift       & +0.0093 & +0.0074 & +0.0074 & $[-0.0002, +0.0144]$ & 0.029 \\
combination & +0.0001 & +0.0012 & {--}    & $[-0.0096, +0.0116]$ & 0.431 \\
\bottomrule
\end{tabular}

  \caption{%
    \textbf{One day of execution lag moves momentum and drift by about $0.002$ and the other two by less; only earnings drift was
    close enough to zero for that to matter.}
    Cross-sectional IC at lag zero, lag one, and under the timing-aware construction on the point-in-time universe, with
    100{,}000-resample intervals and the one-sided bootstrap mass at or below zero. Drift lands at
    $0.029$, which does not clear a family-wise threshold over twenty estimates.}
  \label{tab:lag}
\end{table}

\begin{table}[tbp]
  \centering
  % Source: recomputed from build_signals + raw_signals/combo_from_raw on 2019-06-28.
\begin{tabular}{@{}lp{0.62\linewidth}@{}}
\toprule
long book on 2019-06-28 & names \\
\midrule
current constituents & 26 names; 16 of them (62\%) also appear in the \\
(top quintile of 150) & point-in-time book \\
\addlinespace
held \emph{only} by the      & \texttt{TER LITE BABA SMCI BE ASML ON CRWD CAR NXPI} \\
current-constituent universe & \\
\addlinespace
point-in-time cross-section & 91 names \\
(top quintile of $\approx$460) & \\
\addlinespace
held \emph{only} by the      & \texttt{CTVA VLO DINO EOG LUMN BBWI BBY QRVO PSX} \\
point-in-time universe       & \texttt{DVN FLS EA} \\
\bottomrule
\end{tabular}

  %! PARA: Long-book holdings on one date under each universe, the table that makes the winner filter visible by name.
  \caption{%
    \textbf{The winner filter is visible by name.}
    Long-book holdings on 2019-06-28 under each universe. The ten names held only by the
    current-constituent universe are semiconductor and growth companies that went on to become very
    large; the twelve shown of the seventy-five held only by the point-in-time universe are energy, retail and telecom names
    that did not. We show one date, chosen without reference to the outcome; the two books
    overlap on 62\% of the smaller one.}
  \label{tab:holdings}
\end{table}

\section{Why better modelling is unlikely to recover it}
\label{sec:mechanism}
%! SECTION: The one price feature this pipeline's signal is built from carries about an order of magnitude more information about the dispersion of returns than about their direction, which is why the corrected result is unlikely to be a training shortfall.

%! PARA: We ask whether the corrected result is a shortfall a larger model could close, and the question has a measurable form.
In this section we ask whether \cref{sec:corrections} describes a shortfall in extraction that a larger model or a better objective could close.
The question has a measurable form: if the inputs carry directional information our arms fail to use, the gap is a modelling problem, and if they do not, no training method will find it.
Everything below is measured on the single momentum feature, in sample, on the 2024 training panel of 36{,}420 rows, and we return to what that scope costs at the end.

%! PARA: A naive reading of mutual information says there is plenty of room, which is the reading we want to defuse.
The first measurement says there is plenty of room.
Estimating the mutual information between the momentum feature and raw seven-day forward returns with a nearest-neighbour estimator~\citep{kraskov2004estimating} gives $0.0397$ nats, a quantity whose finite-sample certification is itself known to be hard~\citep{mcallester2018formal}.
Read through the Gaussian relation between mutual information and correlation, that would permit a correlation of $0.276$.
No arm in our ladder reaches a third of it.

%! PARA: That reading is wrong because mutual information counts every form of dependence, and only one kind is available to a directional cross-sectional signal.
That reading is wrong, and the reason is worth stating carefully because it is easy to repeat.
Mutual information counts every form of statistical dependence between two variables.
A cross-sectionally ranked, dollar-neutral directional signal can monetise only dependence in the conditional mean of the return.
Dependence in its spread contributes to the same estimate and is invisible to such a signal, which is the channel \cref{sec:survives} operates on by other means.

\begin{figure}[tbp]
  \centering
  \includegraphics[width=\linewidth]{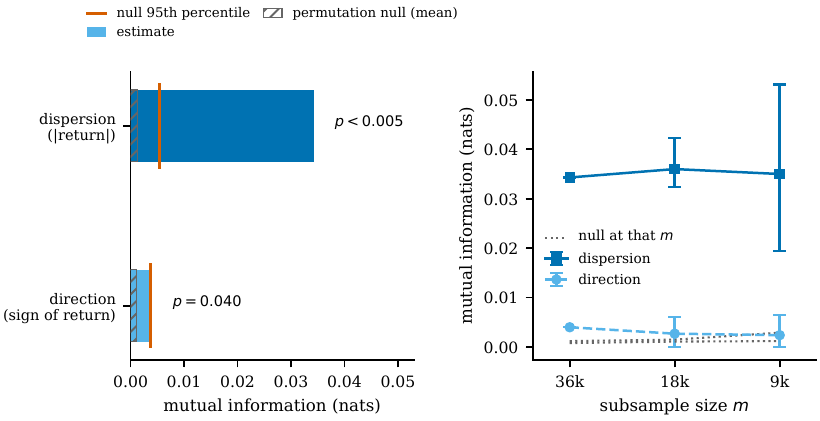}
  \caption{%
    \textbf{One momentum feature carries about an order of magnitude more information about
    dispersion than about direction, and only the dispersion channel stays clear of its noise
    floor.}
    Left: estimated mutual information for each channel against its 21-day date-block permutation
    null. Right: the same estimates on subsamples drawn without replacement, each against a null
    computed at that sample size, with the range over twelve draws. The dispersion channel sits
    about thirty, twenty-four and twelve times its floor at the three sizes; the directional channel falls from five times to
    about twice. This restates a documented stylized fact as a budget; it is not a new claim
    about markets.}
  \label{fig:moments}
\end{figure}

%! PARA: Measuring the two channels separately against a date-block null resolves it, at about eleven to one in favour of dispersion.
Measuring the two channels separately resolves it (\cref{fig:moments}).
The absolute return, the dispersion channel, carries $0.0343$ nats against a permutation null with mean $0.0013$, at $p < 0.005$.
The sign of the return, the directional channel, carries $0.0040$ nats against a null of similar magnitude, at $p = 0.040$.
Net of their nulls the ratio is about eleven to one in favour of dispersion.

%! PARA: The null permutes 21-day date blocks rather than rows, because an i.i.d. shuffle is anti-conservative on an overlapping cross-sectional panel.
The null matters here and the obvious choice is wrong.
An i.i.d. row shuffle treats 36{,}420 rows as independent when the target is a seven-day overlapping return on a 150-name cross-section, which makes the null distribution too narrow.
We permute 21-day blocks of dates instead, matching the block length used for the intervals in \cref{sec:corrections}.
The correction moves the directional channel from $p = 0.030$ to $p = 0.040$ and leaves the conclusion unchanged, which is worth reporting precisely because it could have gone the other way.

%! PARA: The directional excess implies a ceiling near 0.08, and we state the three reasons that number is an approximation rather than a bound.
The directional excess of $0.0030$ nats, read through the same Gaussian relation, corresponds to a correlation near $0.077$.
Three caveats keep this an approximation rather than a bound.
The relation is a max-entropy result for continuous variables, and the directional target is binary, for which it does not hold in general.
The quantity fed into it is an excess over a null rather than a mutual information.
And it returns a Pearson correlation while our reported coefficients are Spearman, which differ by a few percent under a Gaussian copula.
What survives all three is an order of magnitude: the directional channel supports a correlation of roughly $0.08$, not of $0.28$.

%! PARA: The information is in sample on the 2024 panel while the coefficients are out of sample on 2025, so we do not claim saturation.
We also do not claim the ladder saturates that ceiling.
The information is measured in sample on the 2024 panel, while the best arm's $0.064$ is an out-of-sample estimate on the 2025 grid, so the two are not the same measurement.
\Cref{sec:corrections} showed the $0.064$ carries an interval covering zero and that the corrected cross-sectional estimates are near zero on both universes.
The one-sided statement is the one the budget supports: even an arm that extracted the directional channel perfectly would land near $0.08$.
That ceiling is specific to the momentum feature and says nothing about the revision or drift signals in \cref{tab:protocol}.

%! PARA: Estimator discipline cost us one wrong answer, and the failure mode is easy to repeat.
Estimator discipline matters here, and getting it wrong cost us an answer before we caught it.
Our first attempt at an interval resampled rows with replacement and returned $[0.0949, 0.1071]$ around a point estimate of $0.0040$, twenty-five times too high.
Resampling with replacement duplicates rows; a nearest-neighbour estimator then finds neighbours at zero distance, which collapses the marginal neighbour counts that enter its formula negatively and drives the estimate up.
Two things made the failure visible: the interval did not contain its own point estimate, and it exceeded the total mutual information of $0.0397$ nats, which is impossible because the sign is a deterministic function of the return.

%! PARA: Subsampling without replacement, with a null computed at each sample size, shows the dispersion channel far above its floor everywhere and the directional channel at the edge.
Replacing the bootstrap with a permutation test for significance and subsampling without replacement for stability gives a defensible picture, provided each subsample is read against a null computed at its own size.
The dispersion channel sits about thirty times its noise floor at the full sample, twenty-four times at a half and twelve times at a quarter, the floor rising while the estimate holds roughly flat.
The directional channel sits five times its floor at the full sample and about twice at a quarter, with individual draws reaching exactly zero.
The dispersion estimate's mean is flat across sizes while its spread widens, which is what finite-sample bias in this estimator looks like; the directional estimate's distance from its own floor shrinks, which bias alone does not explain.

%! PARA: The two channels are measured with two different estimators, which the ratio inherits.
One asymmetry in the measurement is worth flagging.
The dispersion channel uses the nearest-neighbour estimator for two continuous variables~\citep{kraskov2004estimating}, while the directional channel uses the mixed continuous-discrete variant~\citep{ross2014mutual}, since its target is binary.
The eleven-to-one ratio is therefore a comparison across two estimators with different bias profiles, and we read it as an order of magnitude rather than a precise multiple.

%! PARA: The asymmetry is a documented stylized fact rather than our discovery, and our contribution is measuring it as a budget over the features a pipeline consumes.
This asymmetry is not our discovery.
That returns are close to unpredictable while their volatility clusters and persists has been documented for asset returns since \citet{ding1993long}, on the conditional-heteroscedasticity machinery \citet{engle1982autoregressive} introduced.
It appears in every catalogue of the stylized facts of asset prices~\citep{cont2001empirical}, and is what weak-form efficiency predicts~\citep{fama1970efficient}.
Our contribution is to measure it as a budget, on a feature one of these pipelines consumes, at the horizon and in the cross-section it is trained for.
We measure one feature; the joint information over all sixteen indicators is not bounded by the sum of the marginals and we do not estimate it.

%! PARA: Read as a design instrument the budget says the pipeline's capacity is aimed at the smaller of two channels.
Read as a design instrument the budget is blunt.
Two channels are available, one carries roughly eleven times the other's excess over its own null, and the pipeline spends all of its capacity on the smaller one.
In correlation terms the gap is less dramatic, about $0.25$ against $0.08$, but it points the same way.
What a system aimed at the larger channel looks like is the subject of \cref{sec:survives}.

\section{What survives}
\label{sec:survives}
%! SECTION: A distribution-free exposure controller transfers unchanged to return streams the corrections destroyed, but it is not established to beat volatility targeting on either pin error or drawdown; what does survive the paper's interval standard is that its adaptive threshold is necessary.

%! PARA: We apply an existing online CVaR controller to these return streams and test it against the baseline its own evaluation omits.
In this section we apply an existing online controller for conditional value-at-risk to return streams that include the ones the corrections destroyed, and test it against the baseline its own evaluation leaves out.
Two questions are separable here and we keep them apart, because only one of them gets a clean answer.
Whether the controller transfers to streams with no alpha left is a question about applicability; whether it earns its complexity against the rule a practitioner would use instead is a question about superiority.

%! PARA: The controller holds one exposure scalar and updates it by projected descent on a Rockafellar--Uryasev loss with an adaptively tracked threshold, and we change nothing algorithmic.
The controller of \citet{chen2026adversarially} holds a single exposure scalar $\lambda_t \in [0,1]$ and updates it by projected descent on a Rockafellar--Uryasev loss~\citep{rockafellar2000optimization}.
Its threshold $c_t$ is tracked online by an adaptive subgradient step, in the manner of online conformal methods under distribution shift~\citep{gibbs2021adaptive,zaffran2022adaptive}.
They prove adversarial regret guarantees and asymptotic control of the realised empirical conditional value-at-risk, with no distributional or stationarity assumption.
Our reimplementation is about twenty lines and we make no algorithmic change; the only free quantities are a loss scale and threshold bounds, set once from a 60-day burn-in on each stream.

%! PARA: We run it on six daily return streams at two targets, scoring each cell by relative pin error; because the streams are not independent we report their correlations, and three risk archetypes across six streams is the accurate description and the unit we weight by.
We run it on six daily return streams at two targets, $0.5\%$ and $1.0\%$ daily conditional value-at-risk at $\beta = 0.85$, scoring each cell by relative pin error $|\text{realised}/\text{target} - 1|$.
The streams span three risk profiles: long-only equity beta on both universes and a doubled-exposure version of one, two market-neutral long-short strategies, and one volatile single stock.
They are not independent, so we report their correlations rather than describing them as six separate tests.
The leveraged stream is an exact multiple of one long-only stream, the two long-only streams correlate at $0.90$, and the two long-short streams at $0.85$.
Three risk archetypes across six streams is the accurate description, and it is the unit we weight by below.

%! PARA: The baseline is constant-volatility targeting, given the same risk budget through the Gaussian relation, and how the two methods compare depends on the weighting, so we report all three.
The baseline is constant-volatility targeting, a rule with a well-documented effect on risk-adjusted returns~\citep{moreira2017volatility} that risk-aware trading agents in this literature also omit as a comparator~\citep{benhenda2025finrldeepseek,liu2025finrs}.
Its volatility target is mapped from the same risk budget through the Gaussian relation between standard deviation and conditional value-at-risk, so both methods are given the same information.
How the two methods compare depends on the weighting, and we report all three (\cref{tab:control}).
Over all twelve stream-target cells the controller's mean relative pin error is $3.2\%$ against the targeter's $6.5\%$ once one degenerate cell is excluded, and $5.1\%$ against $7.6\%$ including it.
Weighting the three archetypes equally, which the correlations above say is the honest unit, the margin narrows to $3.8\%$ against $4.6\%$, because six of the eleven non-degenerate cells belong to the single long-only archetype.

%! PARA: The margin does not survive the standard we apply to every other number in the paper, so we withdraw the pin-error claim, and we state the one caveat that cuts the other way rather than leaning on it.
That margin does not survive the standard we apply to every other number in this paper.
A 21-day paired moving-block bootstrap over 500 replicates puts the archetype-weighted difference at $[-5.1\%, +10.0\%]$, with the controller ahead in 51.4\% of them.
One block index is drawn per replicate and applied to every stream, so the correlation between streams is preserved.
We therefore do not claim the controller pins the tail more accurately than volatility targeting; on this evidence the two are indistinguishable on that axis.
One caveat cuts the other way and we state it rather than lean on it.
Block resampling scrambles the regime ordering an online controller adapts to, which could handicap the adaptive method relative to a fixed-window one, so the interval bounds robustness rather than isolating a mechanism.
By cell the record is seven to five.

%! PARA: The degenerate cell is degenerate for a reason worth stating.
One cell is excluded above and the reason is mechanical.
On the combination long-short stream at the $1.0\%$ target, the uncontrolled stream's own tail is $0.899\%$, already inside the target.
No method capped at full exposure can reach it, and even the look-ahead oracle misses by $10.1\%$ there.

%! PARA: The targeter wins two of the three archetypes, the single stock where the Gaussian mapping happens to be exact and the market-neutral archetype, and where it wins is the point.
The targeter wins two of the three archetypes, and where it wins is the point.
On the single stock its error is $0.0\%$ at both targets against the controller's $6.5\%$ and $3.1\%$, because the Gaussian mapping happens to be exact there.
On the market-neutral archetype it wins $3.9\%$ against $4.6\%$.
On the combination long-short stream at the tighter target it both pins better and earns a higher Sharpe ratio, $0.8\%$ and $0.97$ against $2.7\%$ and $0.92$.
A naive rolling ratio of target to trailing conditional value-at-risk is the most accurate non-oracle method in two cells, reaching $0.8\%$ on the momentum long-short at the looser target.
Its mean is nonetheless the worst of the three, at $7.7\%$.

%! PARA: The targeter's error is close to a per-stream constant equal to that stream's departure from the Gaussian mapping, which describes where a distribution-free construction would help without demonstrating that it does.
The shape of the targeter's error describes where a distribution-free construction would help.
Its miss is close to a constant multiplicative bias within each stream: about $10\%$ on the equity-beta streams, $5\%$ on the momentum long-short, and near zero on the single stock.
That bias is the degree to which each stream's volatility-standardised tail departs from the Gaussian shape the mapping assumes.
Where the targeter's error is large is therefore where its Gaussian mapping is most wrong, which is the quantity a distribution-free construction is built to avoid needing.
We report this as a description of the targeter's error shape, not as a demonstrated advantage: the margin it would explain is the one the bootstrap above cannot separate from zero.
The combination long-short stream is the exception, going from $0.8\%$ to $19.8\%$ across the two targets rather than holding a constant bias.
The larger figure is the degenerate cell excluded above, so this exception is mechanical rather than informative about error shape.

%! PARA: The drawdown result is uniform by sign but confounded by exposure and not separable once an interval is attached.
On drawdown the sign is uniform: at both targets and on all six streams the controlled series has the lower maximum drawdown, by $0.5$ to $7.4$ percentage points.
That comparison is confounded, and the confound runs in the direction that flatters the controller.
It holds lower mean exposure than the targeter in all twelve cells, so part of any drawdown reduction is arithmetic rather than timing.
Scaling the targeter down to the controller's own mean exposure in each cell, which keeps both inside $[0,1]$, costs one cell: the sign is uniform in eleven of twelve rather than twelve.

%! PARA: Attaching the same interval we attach to every negative result removes the rest of the drawdown claim, and the way it fails is worth stating precisely: the observed advantage sits at the 0.9th percentile of its own resampling distribution.
Attaching the same interval we attach to every negative result removes the rest of the claim.
Archetype-weighted, the controller's maximum drawdown is $11.0\%$ against the targeter's $13.4\%$ at matched exposure, a difference of $-2.4$ percentage points.
That difference does not survive resampling, and the way it fails is worth stating precisely rather than as an interval.
Over 2000 paired replicates the controller is ahead in $33.9\%$ of them, the median replicate favours the targeter by $+0.8$ percentage points, and the observed $-2.4$ sits at the $0.9$th percentile of the resampling distribution.
A percentile interval here would not contain its own point estimate, which is itself the diagnostic: the advantage in the realised path is close to the most favourable outcome resampling produces, not a typical one.
Because maximum drawdown is a path statistic, we checked whether this depends on the block length and it does not: at 21, 63, 126 and 252 days the resampling distribution straddles zero every time.
We therefore do not claim the controller lowers drawdown relative to volatility targeting either.
For reference, an oracle targeter whose scale is fitted on the full sample is exact by construction in every non-degenerate cell, so it bounds from above what any better-calibrated targeter could achieve.

%! PARA: Freezing the inner threshold isolates the mechanism, localises it to the fat-tailed streams, and is the one comparison in this section that survives an interval.
Freezing the inner threshold at its burn-in estimate, leaving only the outer exposure descent, isolates which part does the work.
The ablation is not uniformly worse.
On three of the twelve cells it beats the full controller, reaching $0.2\%$ on the point-in-time long-only stream at the tighter target where the full controller reaches $3.1\%$.
On that same stream at the looser target, however, it misses by $14.8\%$ against $4.9\%$.
It collapses on the fat-tailed streams at the tighter target, where its error reaches $96\%$.
Mean exposure falls from $0.11$ to $0.03$ on the single stock and from $0.14$ to $0.04$ on the leveraged one.
Their Sharpe ratios drop from $1.19$ to $0.59$ and from $1.39$ to $0.64$.
A threshold calibrated on a calm burn-in is simply wrong for those streams, and the outer loop alone cannot recover.
This is the one comparison in this section that survives the standard the rest of the paper is held to.
Archetype-weighted over all twelve cells, freezing the threshold moves relative pin error from $5.6\%$ to $43.4\%$, and the paired bootstrap puts that difference at $[-79.0\%, -37.7\%]$, with the full controller ahead in every replicate.
Over the eleven non-degenerate cells the same comparison reads $3.8\%$ against $41.9\%$ (\cref{tab:control}); the sign and the size of the gap do not depend on which unit is used.
What we can claim, then, is not that the construction beats a practitioner's rule, but that its adaptive component is load-bearing within it.

%! PARA: Neither baseline's window was swept, which is the strongest available rebuttal and we state it rather than wait for it.
Two tuning asymmetries are worth stating.
The targeter estimates volatility over a 63-day trailing window and the naive rolling-quantile baseline its quantile over 250 days; neither was swept, and both, like the controller, backfill their burn-in.
The controller's own $\beta$, step size and burn-in were not swept either.
A reader who suspects the baseline is under-tuned has the strongest available rebuttal here, and the oracle targeter bounds how much a better-calibrated targeter could gain.

%! PARA: Costs do not change the control result, and we report them on both universes with their provenance.
Costs do not change the control result, and we report them on both universes so the attractive figures never appear alone (\cref{tab:costs}).
These cost figures were regenerated for this paper from the frozen code and reproduce the project ledger's rows exactly.
Buy-and-hold banding halves turnover from $0.171$ to $0.089$ per day at no cost in gross return and is the only mitigation that pays, which matches the ranking reported for anomaly portfolios generally~\citep{novymarx2016taxonomy}.
Smoothing and staggered rebalancing lag the signal more than they save.
On the current-constituent universe at three basis points one-way plus borrow, the banded strategy nets a Sharpe ratio of $0.63$.
Under control it rises to $0.73$, with realised tail risk at $0.469\%$ against a $0.5\%$ target.
Shifting execution to the following close drops the uncontrolled banded strategy from $0.63$ to $0.31$, so even that figure depends on an assumption we cannot verify without intraday data.

%! PARA: On the point-in-time universe realised tail risk undershoots the target rather than pinning it, because the stream's uncontrolled tail is already close to the budget and mean exposure barely falls; that cell shows indifference to alpha, not accuracy.
On the point-in-time universe the same machinery yields $-0.30$ and $-0.15$.
Realised tail risk there is $0.364\%$ against the $0.5\%$ target, a $27\%$ undershoot rather than a pin.
The stream's uncontrolled tail is already $0.571\%$ and mean exposure only falls to $0.87$, so the controller barely binds.
What that cell shows is not accuracy but indifference to alpha, which is the property the rest of this section is about.

\begin{table}[tbp]
  \centering
  % Source: compare_lab/cvar_control_generality.py (G1d block).
% Relative pin error |realised/target - 1| in per cent.
\begin{tabular}{@{}l S[table-format=2.1] S[table-format=2.1] S[table-format=2.1] S[table-format=2.1] S[table-format=2.1]@{}}
\toprule
unit & {conformal} & {frozen thr.} & {vol.\ target} & {oracle$^\ast$} & {rolling CVaR} \\
\midrule
cell mean, all 12 cells        &  5.1 & 30.7 &  7.6 & 0.8 & 8.3 \\
cell mean, 11 non-degenerate   &  3.2 & 30.9 &  6.5 & 0.0 & 7.7 \\
\addlinespace
long-only equity beta          &  2.0 & 19.6 & 10.0 & 0.0 & 8.7 \\
market-neutral long-short      &  4.6 & 10.1 &  3.9 & 0.0 & 6.9 \\
single stock                   &  4.8 & 96.1 &  0.0 & 0.0 & 5.9 \\
\addlinespace
\textbf{archetype-weighted}    &  \bfseries 3.8 & 41.9 & \bfseries 4.6 & 0.0 & 7.1 \\
\bottomrule
\end{tabular}

  \caption{%
    \textbf{Neither the pin-error nor the drawdown margin over volatility targeting is
    separable from zero; the ablation of the adaptive threshold is.}
    Summary rows only: the cell mean over all twelve stream-target cells, over the eleven
    non-degenerate ones, the three per-archetype means, and the archetype-weighted figure, for
    each method. Per-cell values are in the
    repository release. The targeter wins two of three archetypes and five of twelve cells. The oracle column ($\ast$) calibrates a volatility targeter's scale on the full
    sample and is an upper bound, not a fair comparison.
    Bold marks the archetype-weighted row and the two methods the paper compares, not the lowest value in the row.}
  \label{tab:control}
\end{table}

\begin{table}[tbp]
  \centering
  % Source: compare_lab/cost_haircut_backtest.py and pit_bounding_backtest.py.
% Regenerated 2026-08-12 from the frozen code; every row reproduces the ledger exactly.
\begin{tabular}{@{}l S[table-format=1.3] S[table-format=+1.2] S[table-format=+1.2]@{}}
\toprule
mitigation & {turnover/day} & {net Sharpe} & {\;+ control} \\
\midrule
\multicolumn{4}{@{}l}{\emph{current-constituent universe, 3\,bps one-way + borrow}} \\
unbuffered daily quintile      & 0.171 & +0.59 & {--} \\
band 20/35                     & 0.089 & +0.63 & +0.73 \\
EMA-smoothed ranks             & 0.113 & +0.55 & {--} \\
overlapping rebalance, $K=5$   & 0.083 & +0.28 & {--} \\
\addlinespace
\multicolumn{4}{@{}l}{\emph{point-in-time universe, same cost model}} \\
band 20/35                     & 0.080 & -0.30 & -0.15 \\
\addlinespace
\multicolumn{4}{@{}l}{\emph{execution sensitivity}} \\
band 20/35, execute at close $t{+}1$ & 0.089 & +0.31 & {--} \\
\bottomrule
\end{tabular}

  \caption{%
    \textbf{Banding is the only cost mitigation that pays, and what survives it depends on
    same-close execution.}
    Turnover and net Sharpe ratio under each mitigation, on both universes so the profitable
    figures are never shown without the honest ones. These rows were regenerated from the frozen
    code and reproduce the project ledger exactly.}
  \label{tab:costs}
\end{table}

\section{Limitations}
%! SECTION: Our conclusions are bounded to one market, one horizon, one model scale and one signal family; the step from that family to the pipeline is an inference; and the controller comparison establishes no margin over its baseline on either axis.

%! PARA: The corrected protocols were applied to four rule-based signals, and extending the conclusion to the trained arms is an inference we state rather than a measurement we made.
The most important limitation concerns what was measured on what.
The corrected protocols in \cref{sec:corrections} were applied to the four rule-based signals the pipeline combines, because those are the only predictors we can re-score.
The trained language-model arms appear at the pooled protocol only.
Extending the conclusion from the signal family to the pipeline as a whole rests on the protocol result, that this grid cannot separate any arm from zero, and not on a re-scoring of the trained arms.
A reader who rejects that step should read our claims as being about the signal family alone.

%! PARA: The trained arms are single unreplicated runs on a checkpoint whose pretraining may cover the evaluation window.
The trained arms are single runs at 4B parameters whose per-prediction outputs were not retained, so they carry no interval and cannot be repeated across seeds without retraining.
Their hyperparameter search ranges were also not recorded, so they may be under-tuned relative to a baseline that has nothing to tune.
And their base checkpoint is stamped mid-2025 while the evaluation window is the first half of 2025, so we cannot exclude that the pretraining data covers it~\citep{roy2026memguard}.
Each of these on its own would be reason enough not to rest a claim on those arms.

%! PARA: Our negative results are bounded by the same sampling error we use to criticise point estimates elsewhere.
Our negative results are limited by the same sampling error we use to criticise point estimates.
They establish that no arm and no signal separates from its baseline at this resolution, not that any of them is zero.
A real effect of a few thousandths in cross-sectional correlation would be invisible to us and could still matter at scale.
Post-earnings drift is exactly such a case, coming closest to surviving at a one-sided $0.029$.

%! PARA: The universe result splits into a strong attenuation claim and a weaker sign claim, and only the first is coverage-robust.
The universe result is two claims of different strength.
That universe construction accounts for most of the reported performance is supported at every coverage level, including the sub-period where 97.8\% of index members have prices.
That the full-period Sharpe ratio changes sign is not.
The reversal lives in the sub-periods with 88.6\% and 93.3\% coverage, and our bootstrap bounds sensitivity to random thinning rather than to a non-random missing set whose direction we cannot identify.
Our point-in-time universe is also defined by index membership rather than by trailing market capitalisation.
The by-capitalisation variant would be the defensible version of the pipeline's own universe, it needs licensed data we do not have, and it is the one construction that could revive a large-capitalisation claim.

%! PARA: The information measurement uses one feature on one panel in sample, and its directional channel is only marginally significant.
The information measurement uses a nearest-neighbour estimator on a single feature against a single target, in sample, on one training panel.
Its directional channel is significant at $p = 0.040$ and moves under subsampling, so the eleven-to-one ratio supports an order-of-magnitude statement and not a precise bound.
The two channels are also measured with two different estimators, and a joint estimate over all sixteen indicators is not reliably obtainable at this sample size.
We note one live tension.
A literature on the virtue of complexity argues that richly parameterised models reveal predictability simpler ones miss~\citep{kelly2023virtue}, which points the opposite way from our conclusion.
The best machine-learning benchmark on a far wider predictor set nonetheless lands near our pooled estimate~\citep{gu2020empirical}, though our corrected cross-sectional estimates fall below it.
Our measurement speaks only to the single feature and horizon we tested.

%! PARA: The controller comparison has a resolution floor of three archetypes, is confounded by exposure, and neither baseline's window was swept, so no margin over the baseline is established.
The controller is evaluated on six correlated daily equity streams between July 2017 and May 2026.
That sample contains two stress episodes and three risk archetypes, but no systemic banking crisis of the 2008 kind, no other asset class and no other rebalancing frequency.
Neither the controller's own parameters nor the baseline's estimation window were swept.
The targeter's miss is close to a per-stream constant on four of six streams, so a recalibrated or non-Gaussian mapping would close most of the point-estimate gap; the look-ahead oracle targeter bounds how much.
Three limits on that comparison are worth stating together.
Neither the pin-error nor the drawdown margin over the targeter separates from zero: $[-5.1\%, +10.0\%]$ on pin error, and a drawdown advantage that resampling reproduces in only a third of replicates.
The drawdown comparison is also confounded, because the controller runs lower mean exposure than the targeter in all twelve cells, so part of any reduction is arithmetic; matching the exposures costs one cell of the twelve.
And the six streams reduce to three archetypes, which is the resolution floor.
With three effective units this design cannot separate a small margin from zero in either direction, so the absence of a demonstrated margin is not evidence that none exists.
The guarantee is also asymptotic, and realised tail risk overshoots transiently in fast drawdowns, reaching $0.766\%$ against a $0.5\%$ target in 2020.

%! PARA: The cost figures are conditional in three ways.
The cost figures carry three conditions.
They assume same-close execution, and shifting to the following close halves the surviving net Sharpe ratio from $0.63$ to $0.31$.
They were produced on the universe that \cref{sec:corrections} shows is inflated; on the point-in-time universe the same strategy is unprofitable before and after control.
They are regenerated from the frozen code, and reproduce the project ledger's rows exactly.

%! PARA: Everything here concerns one market and horizon, and only the corrections themselves are expected to transfer.
Everything reported here concerns US large-capitalisation equities at a roughly weekly horizon under two universe constructions.
We make no claim about other markets, other horizons, or sparsely covered stocks, where the information available to a text-reading model may well be different.
We expect the three corrections to apply wherever the same three choices are made; the sizes we measure are specific to this setting.

\section{Conclusion}
%! SECTION: Correcting evaluation was cheaper than improving models on this problem, the surviving engineering surface was the tail rather than the mean, and one construction we could not build would decide the remaining question.

%! PARA: Three evaluation choices account for most of the reported edge, each defensible alone and each removing a measurable part of the number.
Three evaluation choices account for most of the reported predictive edge of the pipeline we reimplemented.
Each is defensible in isolation, which is why they survive review.
Each also removes a measurable part of the number.
The label is worth $0.202$ information-coefficient points, and the protocol leaves an interval that swallows all but two of the nine re-scored arms.
The universe costs $0.66$ of Sharpe ratio in the sub-period where 97.8\% of names are present, itself a $[-0.38, +1.75]$ estimate.
After all three and the timing-aware execution treatment, nothing separates from zero at the conventional threshold, though we report this as a bound on resolution and note that post-earnings drift survives to a one-sided $0.029$.

%! PARA: The corrected result is unlikely to be a failure of extraction, because the directional channel is nearly empty to begin with.
The corrected result is unlikely to be a failure of extraction.
Measured on the price feature this pipeline's signal is built from, the information available about the direction of returns is roughly an order of magnitude smaller than the information about their dispersion.
The directional channel is barely distinguishable from its own noise floor.
A larger model aimed at the same feature has at most a couple of points of correlation left to occupy.

%! PARA: What survived every correction was the risk layer, and what survives about it is that it transfers and that its adaptive component is necessary, not that it beats practice.
What survived every correction was the risk layer.
An unmodified distribution-free exposure controller pins tail risk across streams that are profitable, unprofitable and leveraged alike.
It is not established to beat a volatility targeter on either pin error or drawdown once those margins carry intervals, but its adaptive threshold is necessary to it, which is the part that transfers.
Where the targeter misses most is where its Gaussian mapping is most wrong, which is large on equity beta and absent on a single stock, where its error is zero.
That is a description of the baseline's error shape, not a margin we can demonstrate.
An ablation does establish, at interval strength, that the adaptive threshold is what makes the method work at all.

%! PARA: For anyone building in this area the consequence is a reallocation: three corrections that can be applied before a single model is trained were worth more than every modelling lever we tried.
For anyone building in this area the consequence is a reallocation.
Score against the return a portfolio would realise, report daily cross-sectional estimates with intervals over multiple regimes rather than a pooled point estimate on one window, and reconstruct the universe as it stood on each date.
All three can be applied before a single model is trained, and on this problem they were worth more than every modelling lever we tried.
The prediction budget in this pipeline is aimed at the emptier of the two channels its inputs contain; the risk budget is aimed at the fuller one.

%! PARA: One construction we could not build would decide the question our universe result leaves open.
One question we could not settle would decide how far the universe result generalises.
Our point-in-time universe is defined by index membership.
The defensible version of the pipeline's own universe is the largest 150 stocks as of each date, which needs historical capitalisations and delisted prices that free data does not provide.
A result showing that a signal ranks inside that universe, with intervals and at defensible execution, would overturn what we report; we could not test it, and we think it is the next experiment worth paying for.

\bibliographystyle{plainnat}
\bibliography{refs}

\appendix
\section{Reproduction details}
\label{sec:repro}
%! SECTION: This appendix supplies the definitions, entry points and symbol lists needed to rebuild every number in the paper.

%! PARA: Every experiment is a single CPU script, listed here with what it produces and how long it takes.
Every analysis in this paper is a single script that runs on CPU; the only GPU work is the fine-tuning behind the trained arms, whose configuration we did not record well enough to report.
\Cref{tab:scripts} lists each entry point against the table or figure it produces.
The price and fundamentals inputs are third-party data we cannot redistribute, so they are rebuilt by the two fetch scripts in the same table rather than shipped with the code.
The constituent history is a static file neither script writes; it is read as given.

%! PARA: The reported analysis is cheap, but the project that produced it was not, and we state both.
Reproducing every number in this paper costs about seven and a half minutes of wall time on a 20-core machine, at a peak of about 700\,MB.
That figure covers the analysis only.
The trained arms behind \cref{tab:ladder} required GPU fine-tuning runs.
The project as a whole consumed far more compute than the reported tables, in failed variants, abandoned signal constructions and a hyperparameter search we did not record well enough to report.
We flag that gap rather than imply the reported cost is the project's cost.

\subsection{The label, and the four signals}
%! SECTION: The label transform the first correction removes, given exactly, together with the four rule-based signal definitions.

%! PARA: The label is the transform the first correction removes, so we give it exactly.
The five-class label is cut from a volatility-adjusted blend of forward returns.
Writing $P$ for the adjusted close and $E$ for its exponential moving average with span 3, the blended signal at date $t$ is
\begin{equation}
  s_t \;=\; \sum_{\tau \in \{3,7,15\}} w_\tau \,
            \frac{r^{(\tau)}_t}{\hat\sigma^{(\tau)}_t},
  \qquad r^{(\tau)}_t = \frac{E_{t+\tau} - E_t}{E_t},
  \qquad w = (0.3,\, 0.5,\, 0.2),
  \label{eq:label}
\end{equation}
Each horizon is standardised by its own 20-day trailing standard deviation $\hat\sigma^{(\tau)}_t$ of that horizon's forward EMA return series, so the normalisation sits inside the sum rather than outside it.
The five classes are the quantile cuts of $s$ at $\{0.03, 0.15, 0.53, 0.85\}$, taken over the signal's own distribution, which is what produces the bullish class mix the original pipeline reports.
The forward shift in \cref{eq:label} places future information in the training \emph{answer} and never in the model's input, so it is a label-construction choice and not backtest look-ahead.
\Cref{sec:corrections} scores against $(P_{t+7} - P_t)/P_t$ instead, and the difference between the two targets is the paper's first correction.

%! PARA: Each of the four rule-based signals is written out exactly as implemented, since every protocol and universe number is computed on them.
Each signal is written out below exactly as implemented.
Momentum is $P_t/P_{t-10} - 1$.
Revision is $c_t - c_{t-63}$, where $c$ is a daily forward-filled consensus score $(2n_{\text{SB}} + n_{\text{B}} - n_{\text{S}} - 2n_{\text{SS}})/n$ over the five broker recommendation buckets.
Drift is the most recent earnings surprise $(\text{EPS}^{\text{act}} - \text{EPS}^{\text{est}})/|\text{EPS}^{\text{est}}|$, forward-filled for 90 days and then set missing.
\Cref{sec:corrections} also reports the timing-aware variant, which takes effect one trading day later for announcements released after the close.
The combination is the equal-weighted mean of the three signals' within-date cross-sectional ranks, recomputed inside whichever universe is in force.

\subsection{The point-in-time universe}
%! SECTION: Membership resolution, the rename map's arithmetic, and the eighty names the fetch could not price.

%! PARA: Membership resolution, the rename map's arithmetic, and the eighty names the fetch could not price, so the bound over missing names can be reproduced or replaced.
Membership is resolved as the last constituent snapshot at or before each date.
Over our window the history yields 716 raw symbols, which collapse to 684 companies under the hand-built map in \cref{tab:rename}; one symbol, UTX, is dropped outright because its merger is already carried by another entry.
Of the 684, 565 lie outside our top-150 price store and had to be fetched, and the 81 recorded in \cref{tab:holes} are the names that fetch could not price.
Eighty of them are still unpriceable under the map as shipped, MMC having since been resolved to MRSH.
Those 80 are absent from the cross-section, as are mid-sample delistings after their last quote.
\Cref{sec:corrections} bounds their effect by resampling rather than claiming to correct it, and \cref{tab:holes} is what a reader with licensed data would need in order to replace that bound with a measurement.

\section{Resampling schemes}
%! SECTION: The resampling scheme behind every interval in the main text, stated once.
\label{sec:fulltables}

%! PARA: Four schemes cover every interval, and the trained arms have none.
Each interval in the main text was produced by one of four schemes, named here once rather than repeated in every caption.
Those schemes are rows for the pooled protocol, dates for the two single-window daily protocols, and 21-day moving blocks for the two decade protocols.
The protocol and universe intervals use 2000 resamples from a generator seeded at zero; the lag intervals use 100{,}000, and the controller comparisons in \cref{sec:survives} use 500 (300 for the ablation), all from the same seed.
The trained arms appear as single-run point estimates at the pooled protocol only, without intervals, because their per-prediction outputs were not retained.
The cost rows were regenerated for this paper from the frozen code and reproduce the project ledger's rows exactly.

\section{Estimator diagnostics}
\label{sec:diagnostics}
%! SECTION: We record the failed bootstrap and the permutation designs rather than deleting them.

%! PARA: We record the failed bootstrap rather than deleting it, because the failure mode is easy to repeat and hard to notice.
We record the failed bootstrap described in \cref{sec:mechanism} rather than deleting it.
Resampling rows with replacement to build an interval around a nearest-neighbour mutual-information estimate produces duplicate rows, which the estimator reads as neighbours at zero distance, inflating the estimate by more than an order of magnitude.
Two checks caught it: the interval did not contain its own point estimate, and it exceeded the total mutual information, which is impossible for a channel that is a deterministic function of the same target.
Jittering the duplicates would have hidden the tie structure rather than fixed it, which is why we changed procedure instead.

%! PARA: The permutation nulls and subsample estimates are reported under both null designs and at every sample size.
We report the permutation null for both information channels under both designs, the i.i.d.\ row shuffle we discarded and the 21-day date-block shuffle we use, at 200 shuffles each.
The blocked design moves the directional channel from $p = 0.030$ to $p = 0.040$ and the dispersion channel stays below the reporting floor of $1/(B+1) = 0.005$ in both.
Subsample estimates are taken at the full sample, one half and one quarter, over twelve draws without replacement at each reduced size, each against a null computed at that size, with the range across draws given in \cref{fig:moments}.

\begin{table}[tbp]
  \centering
  % Entry points. Runtimes measured on a 20-core machine with a warm page cache.
% Column 2 is a p{} so the long "imported by four above" cell wraps instead of pushing the
% wall column off the page; the module prefix moved to the caption, which was column 1's
% width driver.
\begin{tabular}{@{}l p{0.46\linewidth} r@{}}
\toprule
script & produces & wall \\
\midrule
\texttt{ceiling\_probe}            & \cref{tab:ladder} rule-based rows, \cref{fig:moments}   & 114\,s \\
\texttt{protocol\_audit}           & \cref{tab:protocol}, \cref{tab:lag}                     & 26\,s \\
\texttt{pit\_bounding\_backtest}   & \cref{fig:universe}, \cref{tab:costs} (lower block)     & 30\,s \\
\texttt{cvar\_control\_generality} & \cref{tab:control}, \cref{fig:ladder} (lower panel)     & 4\,s \\
\texttt{control\_intervals}        & every interval in \cref{sec:survives}                   & 263\,s \\
\texttt{cvar\_conformal\_backtest} & controller, baselines and signals; imported by four above & --- \\
\texttt{cost\_haircut\_backtest}   & \cref{tab:costs} (upper block)                          & 2\,s \\
\addlinespace
\multicolumn{3}{@{}l}{\emph{data acquisition, run once}} \\
\texttt{fetch\_pit\_prices}        & point-in-time price panel and the hole list             & --- \\
\texttt{fetch\_pit\_finnhub}       & recommendation and earnings extras                      & --- \\
\bottomrule
\end{tabular}

  \caption{%
    \textbf{Every reported number is reproducible in about seven and a half minutes of CPU time.}
    Entry points, what each produces, and measured wall time on a 20-core machine. Each is run as
    \texttt{uv run python -m compare\_lab.<name>}. The two fetch
    scripts rebuild the third-party inputs we cannot redistribute.}
  \label{tab:scripts}
\end{table}

\begin{table}[tbp]
  \centering\small
  % Hand-built symbol map, 37 entries; UTX is dropped as an unresolvable duplicate.
% six ticker columns run 16pt over \linewidth at default padding.
\setlength{\tabcolsep}{4pt}
\begin{tabular}{@{}llllll@{}}
\toprule
\multicolumn{6}{@{}l}{\emph{ticker renames applied before matching prices to membership}} \\
\midrule
ABC\,$\to$\,COR   & ADS\,$\to$\,BFH   & ANTM\,$\to$\,ELV  & BBT\,$\to$\,TFC   & BK\,$\to$\,BNY    & BLL\,$\to$\,BALL \\
CBS\,$\to$\,PSKY  & CDAY\,$\to$\,DAY  & CHK\,$\to$\,EXE   & COG\,$\to$\,CTRA  & CTL\,$\to$\,LUMN  & FB\,$\to$\,META \\
FBHS\,$\to$\,FBIN & FISV\,$\to$\,FI   & FLT\,$\to$\,CPAY  & GPS\,$\to$\,GAP   & HCP\,$\to$\,DOC   & HFC\,$\to$\,DINO \\
HRS\,$\to$\,LHX   & JEC\,$\to$\,J     & KORS\,$\to$\,CPRI & LB\,$\to$\,BBWI   & MMC\,$\to$\,MRSH  & MYL\,$\to$\,VTRS \\
NLOK\,$\to$\,GEN  & PARA\,$\to$\,PSKY & PEAK\,$\to$\,DOC  & PKI\,$\to$\,RVTY  & RE\,$\to$\,EG     & RTN\,$\to$\,RTX \\
SQ\,$\to$\,XYZ    & SYMC\,$\to$\,GEN  & TMK\,$\to$\,GL    & VIAC\,$\to$\,PSKY & WLTW\,$\to$\,WTW  & WRK\,$\to$\,SW \\
WYND\,$\to$\,TNL  &                   &                   &                   &                   & \\
\bottomrule
\end{tabular}

  \caption{%
    \textbf{The map has thirty-seven entries, of which thirty-six occur in our window and thirty-one actually merge two symbols; the remaining five are relabels of a symbol whose new name never appears. With one merger dropped outright, $716 - 1 - 31 = 684$.}
    Without this map a company changing ticker appears as one name delisting and another listing,
    which would inflate the apparent survivorship problem rather than measure it.}
  \label{tab:rename}
\end{table}

\begin{table}[tbp]
  \centering\small
  % The 81 canonical symbols that were index members in-sample and return no free
% post-delisting price history. These are absent from the point-in-time cross-section.
\begin{tabular}{@{}llllllll@{}}
\toprule
\multicolumn{8}{@{}l}{\emph{81 members with no recoverable price history}} \\
\midrule
AABA & ABMD & AGN  & ALXN & ANSS & ARNC & ATVI & BCR \\
BHGE & CA   & CELG & CERN & CMA  & CTLT & CTRA & CTXS \\
CXO  & DAY  & DFS  & DISCA& DISCK& DISH & DNB  & DO \\
DRE  & DWDP & ENDP & ETFC & FI   & FL   & FLIR & FRC \\
FTR  & GGP  & HAR  & HBI  & HES  & HOLX & IPG  & JNPR \\
JWN  & K    & KSU  & LLL  & LLTC & LM   & LVLT & MJN \\
MMC  & MNK  & MON  & MRO  & MXIM & NBL  & NFX  & NLSN \\
PBCT & PDCO & PX   & PXD  & RAI  & RHT  & SATS & SEE \\
SIVB & SNI  & SRCL & STJ  & SWN  & TGNA & TIF  & TSS \\
TWTR & VAR  & VIAB & WBA  & WCG  & WFM  & XEC  & XL \\
XLNX &      &      &      &      &      &      & \\
\bottomrule
\end{tabular}

  \caption{%
    \textbf{The 81 names our point-in-time fetch could not price.}
    None of the 81 appears in the final constituent snapshot and none returns price history
    today, so as far as we can test they are all delistings and acquisitions. One, MMC, would
    now be resolved by the rename map in \cref{tab:rename}; its presence dates the fetch to
    before that entry. We cannot distinguish a name that delisted before the fetch ran from one
    the fetch simply failed on, which is why we describe the list by what produced it. They are
    absent from the cross-section either way, which is what the bootstrap in
    \cref{sec:corrections} bounds; a reader with licensed data can replace that bound with a
    measurement using this list.}
  \label{tab:holes}
\end{table}

\end{document}